\documentclass[pdflatex,sn-mathphys-num]{sn-jnl}

\usepackage{graphicx}%
\usepackage{multirow}%
\usepackage{amsmath,amssymb,amsfonts}%
\usepackage{amsthm}%
\usepackage{mathrsfs}%
\usepackage[title]{appendix}%
\usepackage{xcolor}%
\usepackage{textcomp}%
\usepackage{manyfoot}%
\usepackage{booktabs}%
\usepackage{algorithm}%
\usepackage{algorithmicx}%
\usepackage{algpseudocode}%
\usepackage{listings}%
\usepackage[utf8]{inputenc}

\theoremstyle{thmstyleone}%
\theoremstyle{thmstyletwo}%

\theoremstyle{thmstylethree}%

\begin{document}

\title[Confined spin-kink spectra in quasi-one-dimensional antiferromagnets SrCo$_{2}$V$_{2}$O$_{8}$ and BaCo$_{2}$V$_{2}$O$_{8}$]
{Confined spin-kink spectra in  quasi-one-dimensional antiferromagnets  SrCo$_{2}$V$_{2}$O$_{8}$ and BaCo$_{2}$V$_{2}$O$_{8}$}




\author[1,2]{\fnm{Fa-Kai} \sur{Wen}}
\equalcont{These authors contributed equally to this work.}

\author[3]{\fnm{Fei-Yang} \sur{Liu}}
\equalcont{These authors contributed equally to this work.}

\author[3]{\fnm{Xiaowen} \sur{Zhang}}
\equalcont{These authors contributed equally to this work.}

\author[4]{\fnm{Shao-Jian} \sur{Jiang}}

\author[5]{\fnm{Tao} \sur{Hong}}





\author*[6]{\fnm{Hai-Qing} \sur{Lin}}
\email{hqlin@zju.edu.cn} 

\author*[3]{\fnm{Jun} \sur{Zhao} }
\email{zhaoj@fudan.edu.cn}

\author*[1,7,8]{\fnm{Xi-Wen} \sur{Guan}}
\email{xiwen.guan@anu.edu.au}


\affil[1]{\orgname{Innovation Academy for Precision Measurement Science and Technology, Chinese Academy of Sciences}, \orgaddress{ \city{Wuhan}, \postcode{430071}, \country{P. R.  China}}}

\affil[2]{\orgdiv{College of Physics and Electronic Information}, \orgname{Yunnan Normal University}, \orgaddress{ \city{Kunming}, \postcode{650500},  \country{P. R. China}}}

\affil[3]{\orgdiv{State Key Laboratory of Surface Physics and Department of Physics}, \orgname{Fudan University}, \orgaddress{ \city{Shanghai}, \postcode{200433},  \country{P. R. China}}}

\affil[4]{\orgdiv{School of Physical Science and Technology}, \orgname{Tiangong University}, \orgaddress{ \city{Tianjin}, \postcode{ 300387},  \country{P. R. China}}}

\affil[5]{\orgdiv{Neutron Scattering Division}, \orgname{Oak Ridge National Laboratory}, \orgaddress{\city{Oak Ridge}, \state{Tennessee}, \postcode{37831}, \country{USA}}}

\affil[6]{\orgdiv{Institute for Advanced Study in Physics and School of Physics}, \orgname{Zhejiang University}, \orgaddress{ \city{Hangzhou}, \postcode{310058},  \country{P. R. China}}}

\affil[7]{\orgname{Hefei National Laboratory}, \orgaddress{ \city{Hefei}, \postcode{230088}, \country{P. R.  China}}}

\affil[8]{\orgdiv{Department of Fundamental and Theoretical Physics, Research School of Physics}, \orgname{Australian National University}, \orgaddress{ \city{Canberra}, \postcode{0200}, \state{ACT}, \country{Australia}}}



\abstract{

Confined spin kinks in quasi-one-dimensional (1D) antiferromagnets enable the study of emergent symmetries, most prominently the integrable $E_8$ quantum field theory.
 However, it remains unclear to what extent sharp spectral modes in real materials arise from integrable $E_8$ physics or are shaped by microscopic non-integrable confined spin kinks. 
 Using a projected two-domain-wall description, we analytically calculate transverse dynamical structure factors and compare them with measured neutron-scattering spectra for SrCo$_{2}$V$_{2}$O$_{8}$ and BaCo$_{2}$V$_{2}$O$_{8}$. 
 The calculation microscopically accounts for the mixing of confined spin-kink configurations, capturing measured peak positions, line shapes, and scaling relations with good overall agreement for both compounds. 
 Although the resulting sharp modes show an $E_8$-like mass hierarchy over a finite magnetic-field window, linking them to $E_8$ quantum field theory  requires full agreement beyond selected mass ratios,  spectral weights, dispersions, and scaling behavior. 
 Our projected framework provides decisive spin configurations for these comparisons, with extensions incorporating the omitted higher domain-wall sectors are needed to interpret $E_8$-like spectra beyond the integrable limit.


}




\maketitle

\section{Introduction}\label{sec1}

In a one-dimensional (1D) antiferromagnetic spin-$1/2$ Heisenberg chain, the elementary excitations are known to form a  continuum of spinons \cite{PhysRevLett.91.037205,Mourigal:2013,PhysRevB.96.220401,BREUNIG2017,Channarayappa2024}, which are fractionalized quasiparticles that govern spin fluctuations.
The  low energy spin dynamics and correlation  are described by a Tomonaga-Luttinger liquid \cite{Giamarchi:2004,HaukeNatPhys2016}.
%
In this context, the 1D Ising model in a transverse magnetic field provides a key benchmark for studying the critical behavior of quantum many-body systems. 
%
%
In the ferromagnetic (ordered) phase, spontaneous symmetry breaking occurs along the z-axis, with two degenerate ground states (spin up or spin down), and neutron scattering excites kink and antikink quasiparticles, forming the domain wall states.
In the paramagnetic (disordered) phase, quasiparticles are generated by spin flips--specifically, these excitations correspond to individual spins reversing against the applied field, with a Zeeman energy cost that increases as the field is strengthened.

However, from the perspective of quantum field theory, one may introduce deformations of the primary fields  to drive the system from a conformal field theory (CFT) to an emergent massive quantum field theory (QFT) at the critical point.
A longitudinal field strongly modifies the quasiparticle behavior in the ordered phase. 
Within the Ising QFT, even an extremely weak z-axis deformation field can induce novel kink bound states, leading to massive excitations.
These massive quasiparticles - known as mesons - represent a characteristic signature of emergent symmetries near the critical point \cite{book_Sachdev2011}.
Zamolodchikov \cite{Int.J.Mod.Phys.A4.4235.1989} proposed a massive QFT supporting eight stable
massive quasiparticles  in the scaling limit, revealing a subtle emergent  $E_8$ symmetry.
Dynamic response functions can be directly employed to characterize the correlations between these quasiparticles in realistic experimental probes, including nuclear magnetic resonance, electron spin resonance, resonant inelastic X-ray scattering, and inelastic neutron scattering \cite{Science.327.177.2010, Nat.Phys.14.716.2018, Phys.Rev.Lett.123.027204.2019, J.Phys.Soc.Jpn.82.033706.2013, Phys.Rev.Lett.123.067203.2019, Nature554.219.2018, Phys.Rev.Lett.121.103001.2018, Science.376.1305.2022, National.Science.Review.12.nwaf294.2025, PhysRevB111.L201117.2025}.
Consequently,  a wealth of intriguing phenomena has been observed experimentally, such as spin excitations \cite{Phys.Rev.Lett.124.257201.2020}, complex bound states of magnetic excitations \cite{Nat.Phys.16.625.2020}, spinon confinement \cite{Nat.Phys.6.50.2010, Nat.Commun.10.1123.2019, Phys.Rev.B98.180406R2018, Phys.Rev.B96.054423.2017}, and spin-charge separation \cite{Science.376.1305.2022, Phys.Rev.Lett.125.190401.2020}.
The study of the confinement and deconfinement of fractional quasiparticles provides a versatile paradigm for understanding  emergent phenomena in modern physics, as reviewed in \cite{J.Stat.Mech.P01002.2011, Yang2023-JPA, Lenceses-JPA}.

 In recent years, there has been considerable interest in the study of confined spinons  in spin-$1/2$ Ising-like quasi-1D magnetic materials with an anisotropy, such as 
 CoNb${}_2$O${}_6$  \cite{Science.327.177.2010}, BaCo$_2$V${}_2$O$_8$ \cite{Nat.Phys.14.716.2018, Phys.Rev.Lett.123.027204.2019, J.Phys.Soc.Jpn.82.033706.2013}, and SrCo$_2$V${}_2$O$_8$ \cite{Phys.Rev.Lett.123.067203.2019,Phys.Rev.B96.054423.2017,Wang-PhysRevB.91.140404}, which host exotic massive excitation spectra.
 The emergent $E_8$  spectrum  was experimentally evidenced through measuring the spin-spin correlation function in a zig-zag ferromagnetic Ising chain CoNb${}_2$O${}_6$ by Coldea et al. in \cite{Science.327.177.2010}. 
 It was found that the ratio of the first two light excitation modes approaches the golden mean  $(1+\sqrt{5})/2$
 as the transverse field nears the critical value. 
 This behavior matches the theoretical prediction  in the $E_8$  spectrum \cite{Int.J.Mod.Phys.A4.4235.1989}.
 However, later studies have proposed alternative emergent spectra under specified coupling regimes \cite{f32m-kkzm,PhysRevB111.L201117.2025}. 
Against this background, the 1D transverse-field Ising model and spin XXZ model have attracted significant attention for investigating confined spinon excitations \cite{Phys.Rev.B83.020407.2011, J.Magn.Magn.Mater.324.2907.2012, Phys.Rev.Lett.114.017201.2015, Phys.Rev.B102.104431.2020}.

Very recently, the compound BaCo$_2$V${}_2$O$_8$, which features excellent 1D magnetic behavior, strong easy-axis anisotropy, and sufficiently low exchange energy \cite{Phys.Rev.B101.220411R2020}, has been investigated via experimental dynamic structure factor (DSF)  spectroscopy to resolve the $E_8$  spectrum \cite{Phys.Rev.Lett.127.077201.2021, Sci.Bull.69.2974.2024}.
%
Although the neutron scattering spectra show mass ratios close to those predicted by the $E_8$ QFT, the observed spectral line shapes and intensities are not captured by this ideal QFT description.
%
Furthermore, it is intriguing to ask whether the sister compound SrCo$_2$V$_2$O$_8$   \cite{Phys.Rev.Lett.123.067203.2019, Phys.Rev.B103.144405.2021}, for which no 1D quantum critical point has been identified near $3$ T,  can also display an $E_8$-like  spectrum. 
%
%
A precise understanding of such emergent massive excitation spectra in realistic materials like Sr/BaCo$_2$V${}_2$O$_8$  as well as a definitive confirmation of possible 
$E_8$  physics, remains challenging and open to debate.
 
 In this paper, we report  a thorough theoretical and experimental investigation  of  the massive excitations in the quasi-1D antiferromagnets  Sr/BaCo$_2$V${}_2$O$_8$. 
By developing a projected two-domain-wall description, i.e. degenerate many-body perturbation theory, we analytically compute the DSF for the compounds with both inter-/intra-chain interactions and transverse magnetic fields,   and carry out precise neutron scattering measurements of the DSF in  the compound SrCo$_2$V${}_2$O$_8$.
Our theoretical results, including both the peak positions (and their mass ratios) and the line shapes in the DSF, are in good overall agreement not only with  experimental data in  SrCo$_2$V${}_2$O$_8$ but also with previous measurements in BaCo$_2$V${}_2$O$_8$ \cite{Phys.Rev.Lett.127.077201.2021} where an $E_{8}$-like spectrum is present near the quantum critical point.
%
%
At zero  temperature, we find that  the spectra of the low-energy excitations are well captured   by the Green's functions involving short lengths of spin domain walls,  which incorporate  intrachain/interchain couplings and   large two-domain-wall dynamics.
%
%
%
%
%
Our methods  unveil the microscopic origin  of confined spin-kink excitations in realistic quasi-1D magnets and permit interpretation of massive  spectra beyond  the ideal integrable limit.

 \begin{figure}[h]
  \centering
  \includegraphics[scale=0.6]{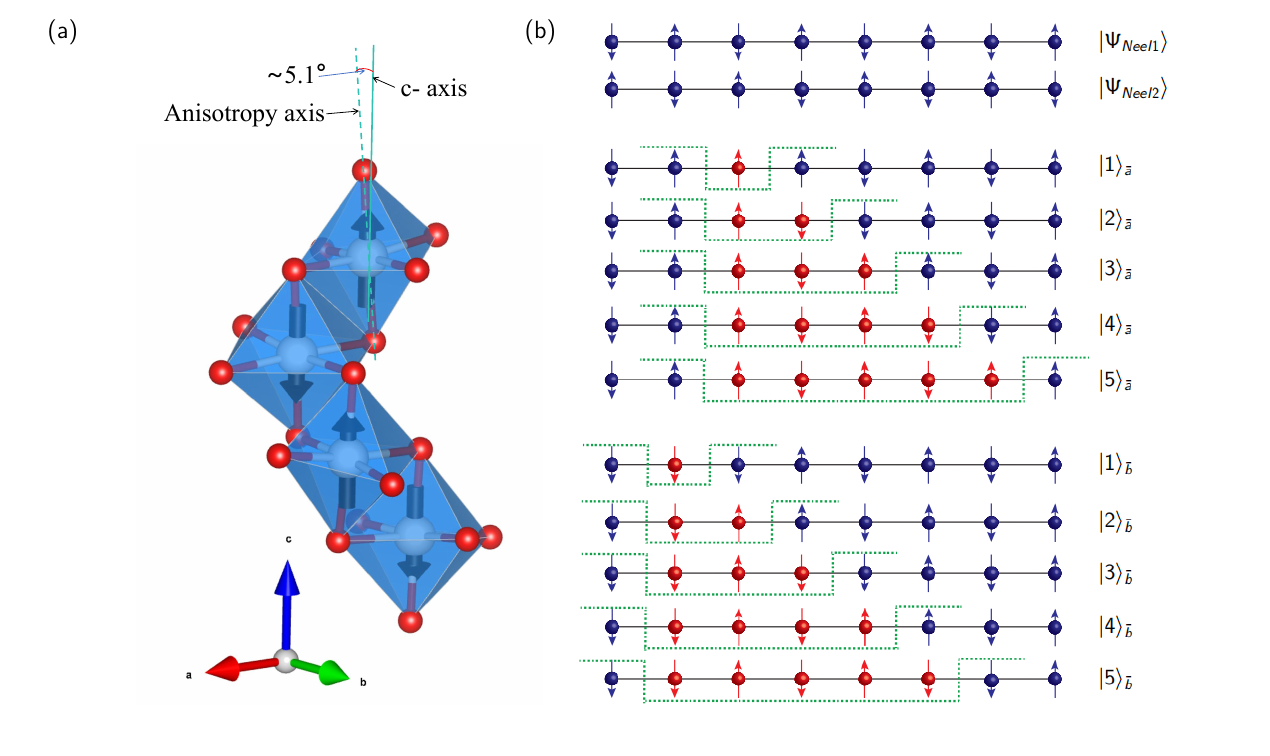}
  \caption{(a)The lattice structure diagram of the material $\mathrm{SrCo}_2 \mathrm{V}_2 \mathrm{O}_8$. The white spheres  represent Co atoms, and the red spheres  represent  O atoms. 
  The Sr and V atoms are not shown in the figure. The blue symbol indicates the direction of each magnetic moment in the antiferromagnetic phase. (b) Upper panel: The degenerate basis states for the perturbation theory from the pure Ising limit; Middle panel: The red spins are flipped ones relative to  the N\'{e}el states $|\Psi_{Neel1}\rangle$, showing the spin wave, 2-magnon to  5-magnon  bound states with the total spin $S^Z=1$ or $0$;  Lower panel: Consists of spin blocks with total spin $S^Z=-1$ or $0$, see  the main text.    }
  \label{SCVO-SYT}
\end{figure}

\section{The model and dynamical structure factor}\label{sec2}
SrCo$_2$V${}_2$O$_8$ crystallizes in  the tetragonal crystal system with lattice constants $a=b=12.267 \text{\AA}$, $c=8.424 \text{\AA}$.
The magnetic Co atoms form distorted octahedra with six neighboring O atoms, with adjacent octahedra sharing edges along the chain direction.
There are four helical chains, each containing four Co ions  within one period  along the crystallographic 
c-direction, as shown in Fig.~\ref{SCVO-SYT}(a).
These chains are well separated by non-magnetic  $\mathrm{VO}_4\left(\mathrm{V}^{5+}\right)$ tetrahedra and $\mathrm{Sr}^{2+}$ ions.
The easy axes of Co${}^{2+}$ ions are tilted away from the chain c-axis by $\sim 5.1^\circ$ among fourfold screw symmetry.
This leads to  anisotropic Land\'{e}  g-tensor producing staggered fields perpendicular to the applied transverse field. 
The interchain interaction is approximately two orders of magnitude weaker than the intra-chain interaction, so the system is well described by a 1D model.
In fact, both Sr/BaCo$_2$V${}_2$O$_8$ exhibit similar lattice structures and correspond to a spin-XXZ model with moderate Ising-type anisotropy.

The effective 1D Hamiltonian to describe  such antiferromagnets Sr/BaCo${}_2$V${}_2$O${}_8$ is given by \cite{Phys.Rev.Lett.127.077201.2021}
\begin{eqnarray}\label{H-BCVO-SCVO}
\mathcal{H} &=& \mathcal{J} \sum_n \left[ S_n^z S_{n+1}^z + \varepsilon ( S_n^x S_{n+1}^x + S_n^y S_{n+1}^y) \right]\nonumber\\
&-& \mu_B g_{yy} H \sum_n \left[ S_n^y  + h_x (-1)^n S_n^x + h_z \cos\left(\pi\frac{2n-1}{4}\right) S_n^z \right] \nonumber\\
&-& \mu_B g_{z} H' \sum_n (-1)^n S_n^z,
\end{eqnarray}
where  $\mathcal{J}>0$  is the antiferromagnetic intrachain coupling in the XXZ Hamiltonian, 
$\varepsilon$ is the anisotropy parameter, $H'$ is  the effective mean field due to interchain coupling, 
$H$ is   the transverse  external field along $[010]$, $\mu_B$ is the Bohr magneton,
$g_{yy}$ is Land\'{e}  g-tensor component  and $h_x$ and $h_z$ are fields induced by $H$. 
$S^{\alpha}(\alpha=x,y,z)$ are the spin angular momentum operators, with  $S^{\pm}=S^{x}\pm \mathrm{i}S^{y}$.
The second line  describes the effect of an applied field along the [010] direction, which induces a staggered field and a four-periodic field.
The last accounts for inter-chain coupling within a chain mean-field approximation in a 3D AFM phase.

Notably, low-energy excitations form confined two-spinon bound states via interchain coupling, yielding massive spectra.
These states have $S^Z_{\rm tot}=\pm 1$ or $0$, governed by the parity of flipped spins between two domain walls, see Fig. \ref{SCVO-SYT}(b). 
In neutron scattering, $S^Z_{\rm tot}= 1,\,-1$and $S^Z_{\rm tot}=0$ bound states correspond respectively to transverse and longitudinal excitations.
The two excitation modes decouple under axial Ising field.
A transverse field, however, induces mode mixing.
Consequently, the respective transverse/longitudinal correlations describe these spin configurations.
When temperature is zero, the transverse DSF is given by
\begin{eqnarray}\label{S_alpha_alpha}
S_{\gamma\gamma} (\omega,Q) = \int_{-\infty }^{\infty}\frac{dt}{2\pi}\langle S_{-Q}^\alpha (0) S_Q^\alpha (t)  \rangle =  \sum_{f} |\langle f|S_Q^\gamma|g\rangle|^2 \delta(\omega-E_f+E_g),
\end{eqnarray}
where $\gamma =x, \,y$  and $S_{Q}^{\gamma}=N^{-1/2}\sum_{j}e^{\mathrm{i}QR_j}S_{j}^{\gamma}$ and  $|\nu\rangle$ ( $\nu =f, g$) is an eigenstate of the Hamiltonian (\ref{H-BCVO-SCVO}) with energy $E_{\nu}$ and $g$ ($f$) represents the ground state (excited state).
Generally, the model (\ref{H-BCVO-SCVO}) is non-integrable, meaning  no closed-form analytical  expression for the full DSF is available for the generic
parameter regime. 
This prevents access to the precise excitation spectrum of such complex compounds.
In this paper, we apply degenerate  perturbation theory to calculate the DSF of Hamiltonian (\ref{H-BCVO-SCVO}).
To first order in perturbation theory, dominant low-energy contributions to the transverse DSF arise from excitations with short lengths of  two-kink domain walls  close, and the DSF is given by Eqs.(\ref{SxxDSF}) and  (\ref{SyyDSF})  (See Methods,  Sec.~\ref{secMethods}).
However, all basis states of  confined  two-domain-walls  with $S^Z_{\rm tot} =\pm 1 $ or $0$  in the Ising limit - which mix at finite
transverse field -  are partially  illustrated in Fig. \ref{SCVO-SYT}(b)  and contribute to the DSF  spectrum  via scattering of full-length domain walls.
The validity and accuracy of our  results  are demonstrated  by convergence with respect to  the  two-domain-walls  at large system sizes  and physical   analysis  discussed in  Supplemental Material (SM) \cite{SM}. 
We will demonstrate  that the experimental spectra of  the antiferromagnets Sr/BaCo${}_2$V${}_2$O${}_8$  at the zone centre position wave vector $(0,0,2)$ are only  described by the transverse DSFs $S_{xx}(\omega,Q)$ and   $S_{yy}(\omega,Q-\pi)$ at $Q=\pi/a$. \footnote{The momentum shift in $S_{yy}(\omega,Q-\pi)$ is caused by the choice of the vector  (\ref{Base-II}) with $\mid j,k+\pi \rangle _\alpha =-\mid j,k\rangle _\beta$,  based on which the effective projection Hamiltonian ${\cal H}_\beta (k)={\cal H}_\alpha  (k-\pi)$, see Eq. (S19) in SM \cite{SM}.}  
Here, $a$ denotes the chemical lattice constant. 
Without loss of generality, we set $a=1$.
The neutron scattering in the $(0,0,2)$ direction can be described by the following formula
\begin{eqnarray}
S_{T}(\omega, Q)=w_{xx}S_{xx}(\omega,Q) + w_{yy}S_{yy}(\omega,Q-\pi), \label{Sxx+Syy}
\end{eqnarray}
where the weights $w_{xx}$ and $w_{yy}$ are related to the spin orientation, determined by experimental neutron scattering, see Ref.  \cite{Nat.Phys.14.716.2018}.
The  derivations of  the transverse  DSFs $S_{\gamma \gamma }(\omega,Q)$ are  presented  in SM  \cite{SM} and  the   Methods. 
We will use Eq. (\ref{Sxx+Syy}) to analyze experimental results for the quasi-1D antiferromagnets 
  Sr/BaCo$_2$V$_2$O$_8$ below.

  %
  %
 
 \begin{figure}[h]
  \centering
  \includegraphics[width=13cm]{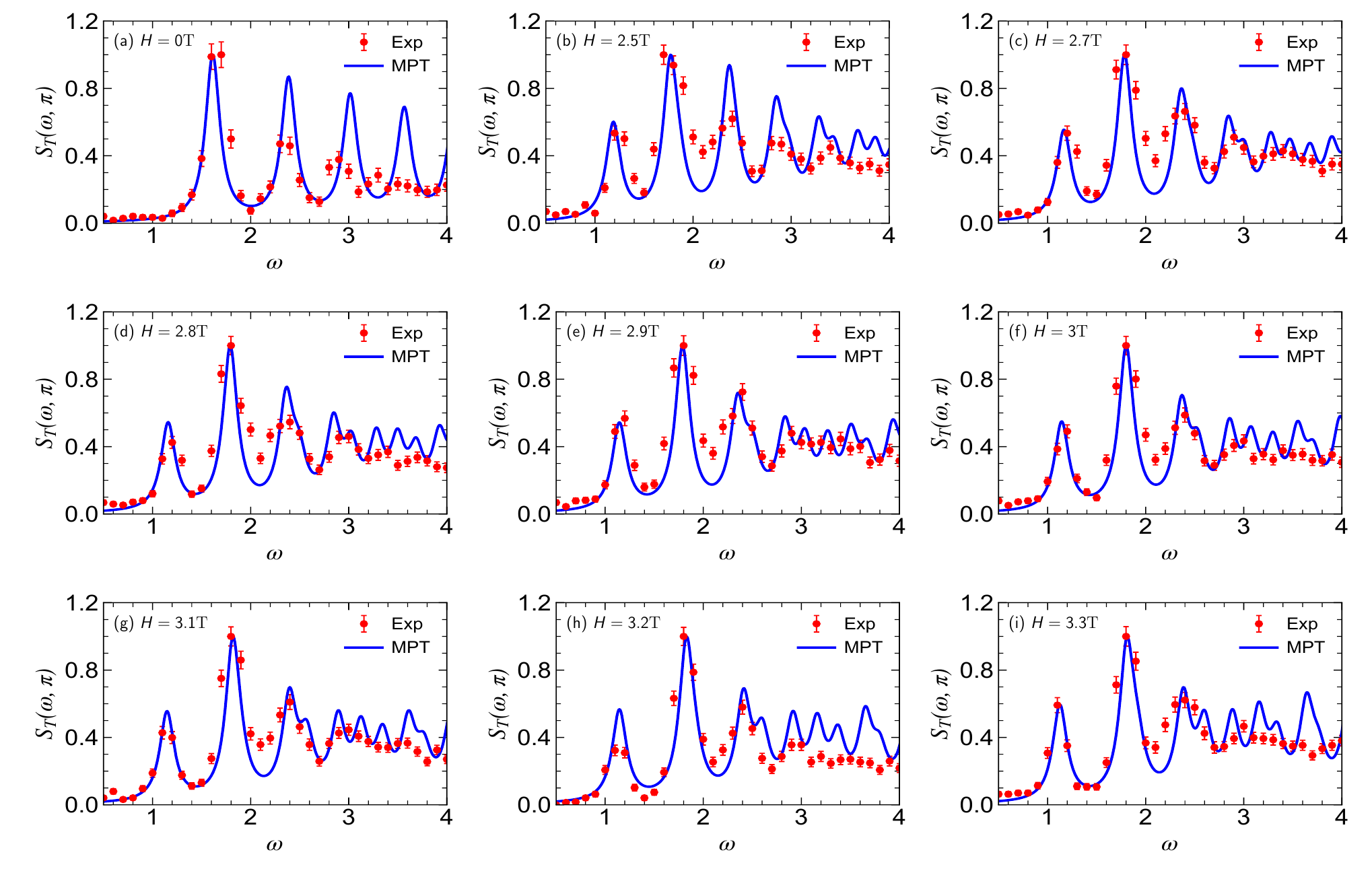}\\
  \caption{(a)-(i) The red solid circles are the normalized transverse DSF data  obtained from inelastic neutron scattering measurements in SrCo$_2$V$_2$O$_8$. The blue curves show  the calculated spectra from equation (\ref{Sxx+Syy}). 
  All spectra were collected at $T=1.5$ K near the 1D antiferromagnetic zone center $(0,0,2)$, with applied transverse fields spanning $0$ - $3.3$ T.
  Vertical error bars represent one standard deviation derived from neutron counting statistics.
  The parameters are $\mathcal{J} = 7.1\mathrm{meV}$, $\varepsilon = 0.454$, $g_{yy} = 3.59$, $h_x = 0.29$, $h_z = 0.14$, $g_{z} = 1$ and $\eta = \mathcal{J}/80$. (a) $\mu_B H'=0.0118\mathcal{J}$,  (b) $\mu_B H'=0.0092\mathcal{J}$, (c) $\mu_B H'=0.0093\mathcal{J}$, (d) $\mu_B H'=0.0095\mathcal{J}$, (e) $\mu_B H'=0.0094\mathcal{J}$, (f) $\mu_B H'=0.0096\mathcal{J}$, (g) $\mu_B H'=0.0099\mathcal{J}$, (h) $\mu_B H'=0.0101\mathcal{J}$, (i) $\mu_B H'=0.0100\mathcal{J}$.  
 }\label{DSF-new-datas}
\end{figure}

\section{Results}\label{sec3}

Zhang et al. \cite{Phys.Rev.B103.144405.2021} recently explored phase transitions and spin excitations in SrCo$_2$V$_2$O$_8$
using inelastic neutron scattering.
At temperatures far below the 3D critical one $T_N$, they observed two distinct sharp modes, interpreted as signatures of spinon confinement.
However, unlike CoNb$_2$O$_6$ and BaCo$_2$V$_2$O$_8$, the transverse field required to reach the 1D QCP in SrCo$_2$V$_2$O$_8$ lies above the 3D critical field of $7$ T \cite{Phys.Rev.Lett.123.067203.2019}, so no 1D quantum critical point has been identified near $3$ T.
As a result, whether SrCo$_2$V$_2$O$_8$ hosts $E_8$  physics remained an open question \cite{PhysRevLett.90.177206}. 
%
%
%
%
Motivated by this issue, we present inelastic neutron scattering measurements on the compound SrCo$_2$V$_2$O$_8$  with improved statistics and a denser set of field points around $3$ T, where a sequence of sharp modes is most prominent. 
%
%
Compared with the previous survey, the present data provide a more systematic field-dependent view of the confined-spinon  spectrum in this field window.
The improved statistics help resolve weaker features and provide a more stringent basis for comparison with theory.


 Fig.~\ref{DSF-new-datas} presents  inelastic neutron scattering measurements of the dynamical correlation function of SrCo$_2$V$_2$O$_8$ under transverse fields from $0$ to $3.3$ T.
%
The spectra were measured at $T=1.5$ K near the 1D antiferromagnetic zone center $(0,0,2)$, allowing a direct comparison between the observed neutron intensity and the calculated transverse DSF.
%
%
Nevertheless, even without clear signatures of a critical magnetic field, the measured spectra in the 3D ordered phase under various transverse fields show very good agreement with our theoretical DSF (\ref{Sxx+Syy}) with $w_{xx}=0.992$ and $w_{yy}=1$ following the neutron scattering cross section formula given in \cite{Nat.Phys.14.716.2018}. 
With the explicit expressions of the transverse DSFs (\ref{SxxDSF}) and  (\ref{SyyDSF}) given in Methods and  supplemental material \cite{SM}, good  agreement is achieved in both line shapes and peak positions for magnetic fields below $3.3$ T.
While the DSFs  (\ref{SxxDSF}) and  (\ref{SyyDSF})   involve Green's functions of a few short spin-reversal segments (domain-walls), they inherently encode multiple large domain wall   scatterings.
Thus, this approach captures the many-body effects arising from inter- and intra-chain interactions and the transverse field, accurately describing the massive excitations in SrCo$_2$V$_2$O$_8$.

\begin{figure}[h]
  \centering
  \includegraphics[width=12cm]{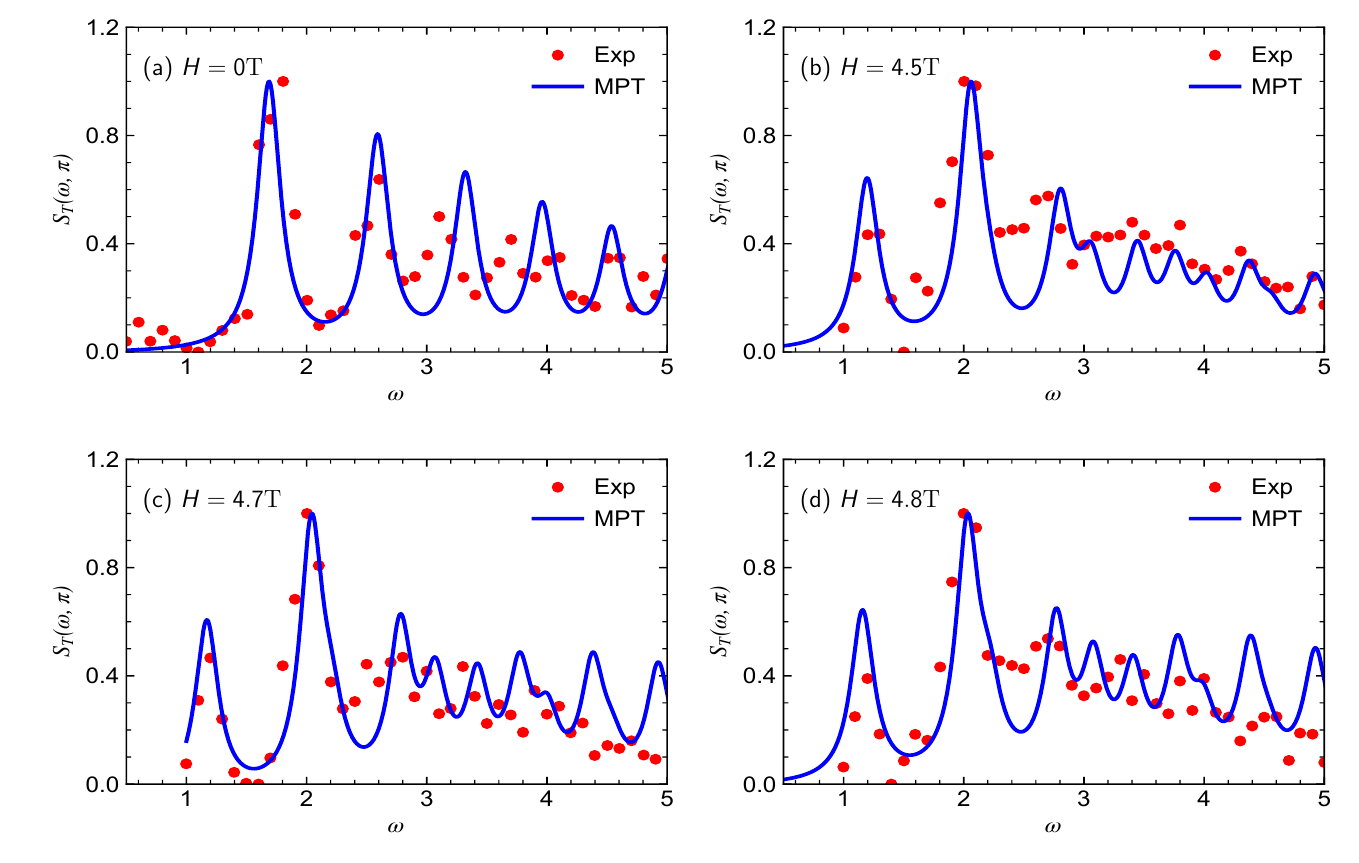}\\
  \caption{(a)-(d) The red solid circles denote the normalized intensity   obtained from inelastic neutron scattering measurements in BaCo$_2$V$_2$O$_8$. 
  The blue solid curves  present  the DSFs  calculated from equation (\ref{Sxx+Syy}).  
  The parameters  are  $\mathcal{J} = 5.8\mathrm{meV}$, $\varepsilon = 0.45$, $g_{yy} = 2.6$,  $h_x = 0.37$, $h_z = 0.14$, $g_{z} = 1$ and $\eta = \mathcal{J}/50$. (a) $\mu_B H'=0.0209\mathcal{J}$,  (b) $\mu_B H'=0.0200\mathcal{J}$, (c) $\mu_B H'=0.0200\mathcal{J}$, (d) $\mu_B H'=0.0200\mathcal{J}$. 
  Experimental data were presented in  \cite{Phys.Rev.Lett.127.077201.2021,Sci.Bull.69.2974.2024}. }\label{BCVO-DSF-FineTune}
\end{figure}

Our theory is further supported by neutron scattering data for the sister compound BaCo$_2$V$_2$O$_8$.  
Zou et al. investigated the $E_8$  spectrum of quasi-1D antiferromagnet BaCo$_2$V$_2$O$_8$ at the critical transverse field 
$H=4.7$ T \cite{Phys.Rev.Lett.127.077201.2021}.
At  $T=0.4$ K, they identified $E_8$  quasiparticles by matching  sharp DSF modes from $E_8$  QFT  to inelastic neutron scattering measurements.
However,  neglecting the spectral weights of these sharp modes from anisotropic exchange interaction  that does not fully describe the actual spin dynamics in this  real material.
Using our analytical  result (\ref{SxxDSF}) and (\ref{SyyDSF}),  we compute the DSFs of antiferromagnetic BaCo$_2$V$_2$O$_8$
for various transverse fields with parameters  $\mathcal{J} = 5.8\mathrm{meV}$, $\varepsilon = 0.45$, $g_{yy} = 2.6$,  $h_x = 0.37$, $h_z = 0.14$, $g_{z} = 1$ and $\eta = \mathcal{J}/50$, see Fig.~\ref{BCVO-DSF-FineTune}. 
Comparisons between our theoretical results and experimental data show overall good agreement for both sharp modes and spectral weights with resolution-broadened spectral profiles,  where the blue curves are calculated from Eq.~ (\ref{Sxx+Syy})   with the experimental  neutron-scattering polarization weights $w_{xx}=0.993$ and $w_{yy}=1$ \cite{Nat.Phys.14.716.2018}. 

\begin{figure}[h]
  \centering
  \includegraphics[width=13cm]{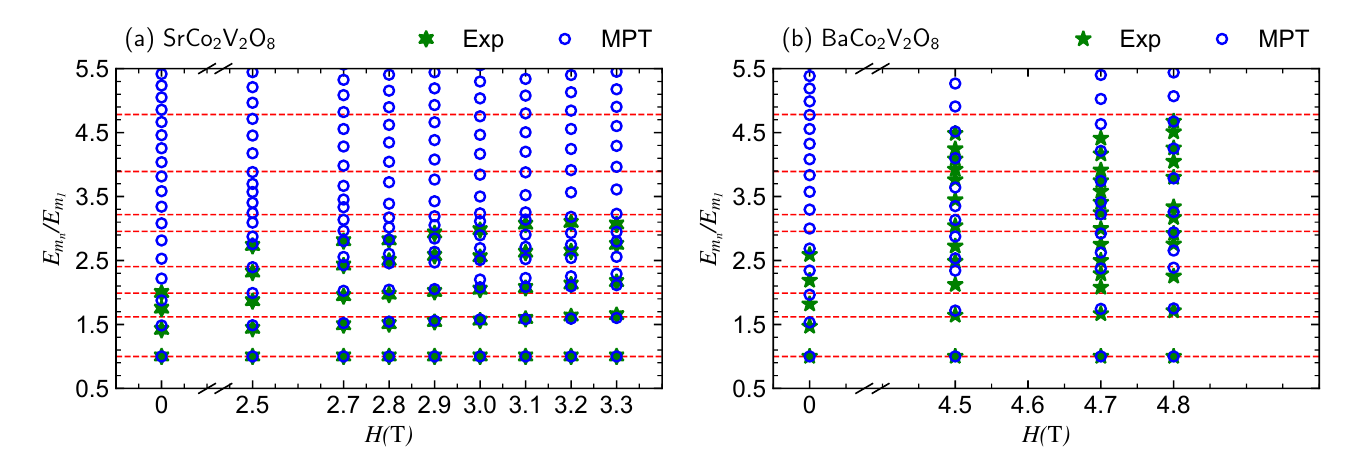}\\
  \caption{The mass ratios of high energy excitation modes with respect to the lowest one  in the materials  Sr/BaCo$_2$V$_2$O$_8$. 
  The green stars denote  the energy ratios  obtained from inelastic neutron scattering measurements. 
  The blue circles denote the peak frequencies calculated from equation (\ref{Sxx+Syy}). 
  The red dashed lines indicate the theoretically expected values from  the $E_8$ excitations, which were  adopted from Ref. \cite{Int.J.Mod.Phys.A4.4235.1989}.}\label{SCVOandBCVO-E8}
\end{figure}

It is subtle to determine whether the observed spectra encode an  $E_8$-like   spectrum  in SrCo$_2$V$_2$O$_8$ under transverse fields. 
In Fig.~\ref{SCVOandBCVO-E8} left panel, we compare theoretical and experimental mass ratios of higher-energy excitations to the lowest mode.
Intriguingly, near a transverse field of $3$ T,  we find that confined-spinon  excitations exhibit a sequence of sharp modes whose energies match up to $5$ light masses of the $E_8$ spectrum, with intensity ratios comparable to those observed at the critical field  $4.7$ in BaCo$_2$V$_2$O$_8$ \cite{Phys.Rev.Lett.123.027204.2019}. 
%
Higher quasi-particle mass ratios  show poorer agreement perhaps due to the first order perturbation theory and  experimental uncertainty at higher energies. 
Green stars denote values from inelastic neutron scattering measurements; blue circles represent peak frequencies calculated from  (\ref{Sxx+Syy}) with analytical  result (\ref{SxxDSF}) and (\ref{SyyDSF}).
Red dashed lines indicate the expected  $E_8$ mass ratios from Ref.~\cite{Int.J.Mod.Phys.A4.4235.1989}.
Our observation strongly suggests that such quasi-1D materials may  exhibit the  $E_8$ spectrum, at least approximately. 
%
%
Indeed, at $H\approx 3\mathrm{T}$, the energy ratios closely match those predicted by $E_8$-like  excitation spectrum, even though no 1D quantum critical point exists at this field (see Fig.~\ref{SCVOandBCVO-E8}).
%
%
%

Moreover, to further validate our theoretical DSF predictions for BaCo$_2$V$_2$O$_8$  
 against the sharp experimental modes, we computed the mass ratios  in the  right panel in Fig.~\ref{SCVOandBCVO-E8}.
 %
 %
The  energy ratios obtained  from Eq.~(\ref{Sxx+Syy}) for both compounds coincide with those expected from $E_8$  excitation theory at a certain magnetic field.
%
%
But, notably, the $E_8$   QFT  form factor from Ref.~\cite{Int.J.Mod.Phys.A4.4235.1989} cannot reproduce the spectral weights and line shapes  of the DSF in these  materials Sr/BaCo$_2$V$_2$O$_8$ due to  neglecting  spin anisotropic  couplings,  transverse staggered  fields  and multiparticle scattering.

This comparison also clarifies the sense in which the observed spectra should be regarded as $E_8$-like rather than the realization of $E_8$ QFT. 
%
%
The mass hierarchy is not determined solely by proximity to the ideal integrable field theory.
 Instead, the microscopic spin Hamiltonian, including Ising anisotropy, interchain mean-field confinement, transverse-field-induced staggered terms, and multi-magnon scattering, provides an essential description of the observed dynamics. 
 %
 %
 In this respect, the spectral weights and line shapes offer a more restrictive test than the peak positions alone, because they are sensitive to how the confined spin-kink states are mixed and redistributed in real materials. 
 %
 %

 In the SM \cite{SM}, we further  demonstrate the existence of the golden mean mass ratio  and the scaling behaviour of the excitation energies with respect to the longitudinal field in the two compounds. 
 The former  is a necessary feature of the ideal $E_8$  mass
spectrum, but its observation alone is not sufficient to establish $E_8$  universality, see  \cite{Science.327.177.2010}.
 While the first $6$ excitation energies of  confined kink-antikinks at  $H=0$ in the two compounds uniformly satisfy the relation
\begin{eqnarray}
E_j=a_{0} +z_j a_{1} \left( \mu_B g_{zz} H^{\prime} \right) ^{2/3}, \quad j=1,\,2\ldots 6,
\end{eqnarray}
with  the zero Airy function points $-z_j$, i.e. $Ai(-z_j) =0$, see Figs.~S5,  S6 in SM \cite{SM}.
%
%
The constants $a_{0}$ and $a_{1}$ are solely determined by the experimental setting \cite{Phys.Rev.B96.054423.2017}.
Near the critical fields for both compounds, we show in Fig.~S7 that our theoretical calculations and experimental data agree with the $E_8$ mass gap
$m_1 =C_{\rm lattice} |H^{'}|^{\frac{8}{15}}$ with  $C_{\rm lattice} =4.40490857\cdots$,  predicted from the quantum field theory \cite{Int.J.Mod.Phys.A4.4235.1989}.
 %

\section{Conclusion}\label{sec5}

We have investigated the dynamical properties of the quasi‑1D antiferromagnets Sr/BaCo$_2$V$_2$O$_8$  both experimentally and theoretically by developing
the projected two-domain-wall description derived from the Ising limit.
We find good overall agreement between theory and experiment across a broad magnetic field range for both compounds.
Our results demonstrate that the two materials exhibit closely related dynamical spectra, an effect originating from their analogous crystal structures and similar confined spin‑kink physics rather than from the 1D critical magnetic field alone.
Accordingly, these two compounds can be described within a unified theoretical framework.
The peak positions (and their mass ratios), spectral scaling law  and line shapes of our theoretical DSF closely reproduce the experimental dynamical data for these compounds.
In particular, favorable theory‑experiment agreement is obtained for the sharp modes of the lighter quasiparticles, including  the golden‑mean mass ratio between the two lightest quasiparticles and spectral scalings (see SM \cite{SM}).
For comparison, the $E_8$ QFT, whose applicability is restricted to the vicinity of the 1D Ising‑type quantum critical point, can capture approximately peak positions and the  mass gap and yet fails to fully account for DSF intensities in these compounds.
Our analytical DSF results, given in Eqs.~(\ref{SxxDSF}) and (\ref{SyyDSF}), efficiently incorporate many‑body effects arising from inter‑ and intra‑chain interactions as well as the transverse field via Green’s function formalisms.
Our results indicate that the spectra of massive quasiparticles originating from confined spin kinks are well reproduced by Green’s functions built from short domain‑wall segments, accounting for scattering by long domain walls.
Consequently, lattice models with anisotropy can fall into the Ising universality class at appropriate parameters.
%
%
The line shapes and spectral weights furnish additional stringent benchmark criteria.
The analysis developed here may be generalized to study confined spin-kink dynamics of other non‑integrable quasi‑1D compounds within the same microscopic DSF framework and provides  valuable insights into further tests of emergent massive QFT  in the  materials of this kind.

\section{Methods}\label{secMethods}

\subsection{Projected two-domain-walls framework }
Following the study of the DSF for  the Heisenberg spin chain with zero magnetic field  \cite{Prog.Theor.Phys.63.743.1980}, here  we consider the model (\ref{H-BCVO-SCVO}) with general magnetic fields. 
For  $\mu_B g_{yy} H/\mathcal{J} \neq 0$,  the $U(1)$ rotational symmetry about the $z$-axis is broken, greatly complicating calculations of the excitation spectrum.
We further develop  the projected two-domain-wall description to  derive the DSF of the spin XXZ model with  magnetic field and staggered fields.
We take $\mathcal{H}_{0}=\mathcal{J} \sum_n  S_n^z S_{n+1}^z$ as the unperturbed Hamiltonian, with the remainder of Hamiltonian (\ref{H-BCVO-SCVO}) as the perturbation.
 $\mathcal{H}_{0}$ has a doubly degenerate ground state corresponding to the N\'eel states
$|\Psi_{Neel1}\rangle=|\downarrow\uparrow\cdots\downarrow\uparrow\rangle$ or 
$|\Psi_{Neel2}\rangle=|\uparrow\downarrow\cdots\uparrow\downarrow\rangle$.
We focus on  low-energy excited states.
The first excited states are highly degenerate, separated from the ground state by $\mathcal{J}$.
Low-lying excited states are formed by flipping blocks of adjacent spins and split into two series:  $\bar{a}$ and $\bar{b}$.
The spin-wave and multiple-magnon bound states with total spin $1$ or $0$  in series $\bar{a}$   are explicitly given by
\begin{eqnarray}
|2\nu-1,k\rangle_{\bar{a}} &=& \sqrt{\frac{2}{N}}\sum_{j}e^{\mathrm{i} kR_j} S_{j}^{+} \prod_{\gamma=1}^{\nu-1} (S_{j+2\gamma-1}^{-}S_{j+2\gamma}^{+} ) |\Psi_{Neel1}\rangle \nonumber\\
&=& \sqrt{\frac{2}{N}}\sum_{j}e^{\mathrm{i} kR_j} |\phi_{2\nu-1}(j)\rangle_{\bar{a}}, \nu=1,2,\cdots,N/2, \label{multiple-bound-state-a1}
\end{eqnarray}
\begin{eqnarray}
|2\nu,k\rangle_{\bar{a}} &=& \sqrt{\frac{2}{N}}\sum_{j}e^{\mathrm{i} kR_j} \prod_{\gamma=0}^{\nu-1}(S_{j+2\gamma}^{+}S_{j+2\gamma+1}^{-}) |\Psi_{Neel1}\rangle \nonumber\\
&=& \sqrt{\frac{2}{N}}\sum_{j}e^{\mathrm{i} kR_j} |\phi_{2\nu}(j)\rangle_{\bar{a}}, \nu=1,2,\cdots,N/2-1. \label{multiple-bound-state-a2}
\end{eqnarray}
Where $k$ is the wave vector and $\nu$ indexes the block length: $\ell =2\nu-1$ or $2\nu$. 
Series $\bar{b}$ comprises spin blocks with total spin $-1$ or $0$,   starting from any even-numbered site in the $|\Psi_{Neel1}\rangle$ state (see Fig.\ref{SCVO-SYT}).
Its excited states exhibit a similar structure to Eqs.~(\ref{multiple-bound-state-a1}) and (\ref{multiple-bound-state-a2}), with operators $S_{j}^{+} $ and $S_{j}^{-} $  interchanged.
%
%
Bound states with $S^Z_{\rm tot} =\pm 1$ correspond to transverse excitation modes, whereas those with $S^Z_{\rm tot} =0$  give rise to longitudinal excitation modes.
An external transverse magnetic field $H$  applied along the y-axis strongly suppresses the response function associated with $S^y$-correlations.
Our neutron scattering measurements focus exclusively on the reciprocal-lattice wave vector
$(0,0,2)$, i.e. Miller index. 
 As such, the measured dynamical neutron-scattering response is predominantly governed by the transverse DSF, which is probed via local $S^x$- and $S^y$-correlation measurements due to the antiferromagnetic ordering.
The spin-flip configurations illustrated here are pivotal for understanding the gapped massive excitation spectra of the quasi-1D antiferromagnetic spin chains.

For a nonzero transverse field $H$, mixing arises between states in series $\bar{a}$ and $\bar{b}$, also see Ising-like spin chain with next nearest neighbour interaction \cite{J.Magn.Magn.Mater.324.2907.2012}.
The appropriate spin-flip states of $\bar{a}$ and $\bar{b}$ 
 for the model can thus be rewritten as
\begin{eqnarray}
|   j,k \rangle_{\alpha } &=& \frac{1}{\sqrt{2}}\left( \left|   j,k \rangle _{\bar{a}} + {e}^{\mathrm{i}\pi \left(   j + 1 \right) }\right|   j,k \rangle_{\bar{b}}\right) ,
~~~  j=1,2,3,\cdots,N-1, \label{Base-I}
\\
|   j,k \rangle_{\beta } &=& \frac{1}{\sqrt{2}}\left( \left|    j,k \rangle_{\bar{a}} + {e}^{\mathrm{i}\pi   j} \right|   j,k \rangle_{\bar{b}}\right) , 
~~~  j=1,2,3,\cdots,N-1. \label{Base-II}
\end{eqnarray}

Using the above states, we calculate the matrix elements of the  Hamiltonian (\ref{H-BCVO-SCVO}),  see detailed calculation in  SM \cite{SM}
\begin{eqnarray}
\begin{array}{lll}
 {}_{\alpha} \langle  j,k | \mathcal{H}  |   j,k\rangle _{\alpha} 
=&  \mathcal{J}   +    j \mu_B g_{z} H' ,~~~j=1,2,3,\cdots,N-1, \\
 {}_{\alpha} \langle  j,k | \mathcal{H}  |   j-2,k \rangle _{\alpha} 
=& \frac{V_1^*}{2} ,~~~j=3,4,\cdots,N-1,\\
 {}_{\alpha} \langle  j, k| \mathcal{H}  |   j-1,k \rangle _{\alpha} 
=&  \left( 1-e^{\mathrm{i}ka} \right) \frac{V_2^*}{2}  e^{-\mathrm{i}\pi   j }  ,~~~j=2,3,\cdots,N-1.  
\end{array} 
  \label{Syy_IP_end}
\end{eqnarray}
Where $a$ is the chemical lattice constant, $V_1=\mathcal{J}\varepsilon \left( 1+ e^{-2\mathrm{i}ka}  \right)$ and $V_2=\mu_B g_{yy} H(\mathrm{i} - h_x)$.
The diagonal energies are measured relative to the
N\'{e}el- state energy.
The above matrix elements can be regarded as a $(N-1)\times (N-1)$ effective Hamiltonian ${\cal H}  (k) $. 
For the two bases, we have $\mid j,k+\pi \rangle _\alpha =-\mid j,k\rangle _\beta$,  based on which the effective projection Hamiltonian ${\cal H}_{\beta } (k)={\cal H}_{\alpha}  (k-\pi)$.

We note that when the system size $N$ is a multiple of 4, all matrix elements contributed by the term $- \mu_B g_{yy} H \sum_n h_z \cos\left(\pi\frac{2n-1}{4}\right) S_n^z$ in the Hamiltonian are zero, see SM \cite{SM}. 
In addition, a similar calculation can be carried out  for the states $ \mid j,k \rangle _{\beta} $.

To   first order in perturbation theory,  the ground state is given by 
\begin{eqnarray}\label{PT_GS}
|g\rangle \simeq |\Psi_{Neel1}\rangle-\frac{1}{\mathcal{J}} H_{xy} |\Psi_{Neel1}\rangle
-\frac{1}{\mathcal{J}}  H_{x} |\Psi_{Neel1}\rangle
-\frac{1}{\mathcal{J}} H_{y} |\Psi_{Neel1}\rangle,
\end{eqnarray}
where  we defined 
$H_{xy} = \mathcal{J} \varepsilon \sum_n  ( S_n^x S_{n+1}^x + S_n^y S_{n+1}^y)$,  
$H_{y} = -\mu_B g_{yy} H \sum_n   S_n^y $ and  $H_{x} = -\mu_B g_{yy} H \sum_n h_x (-1)^n S_n^x$. 
Using  the relations (\ref{S_alpha_alpha}) and (\ref{PT_GS}), as well as the excited states Eqs.~ (\ref{multiple-bound-state-a1}) and (\ref{multiple-bound-state-a2}) of the Hamiltonian (\ref{H-BCVO-SCVO}), the  $x$- and $y$-axis  DSFs  are  given  explicitly  by 
\begin{eqnarray}
S_{xx}(\omega,Q) 
&\simeq&
-\frac{1}{4\pi} \mathrm{Im}\Big[ f_1^2 G_{\alpha}(1,1)
+    \frac{V_1}{2\mathcal{J}}   \frac{V_1^*}{2\mathcal{J}}  G_{\alpha}(3,3) 
+   f_2  f_2^*  \frac{V_2}{2\mathcal{J}} \frac{V_2^*}{2\mathcal{J}}  G_{\alpha}(2,2)  \nonumber\\
&&-   f_1  f_2  \frac{V_2^*}{2\mathcal{J}}  G_{\alpha}(1,2) - f_1 f_2^* \frac{V_2}{2\mathcal{J}} G_{\alpha}(2,1)    + f_2   \frac{V_1}{2\mathcal{J}}  \frac{V_2^*}{2\mathcal{J}}  G_{\alpha}(3,2) \nonumber\\
&&+  f_2^*  \frac{V_2}{2\mathcal{J}}  \frac{V_1^*}{2\mathcal{J}}  G_{\alpha}(2,3) -   f_1   \frac{V_1^*}{2\mathcal{J}}   G_{\alpha}(1,3)   - f_1   \frac{V_1}{2\mathcal{J}}   G_{\alpha}(3,1) 
 \Big], \label{SxxDSF}\\
 S_{yy}(\omega,Q-\pi) 
&\simeq& -\frac{1}{4\pi} \mathrm{Im}\Big[  f_1^2   G_{\beta}(1,1) +    \frac{V_1}{2\mathcal{J}}   \frac{V_1^*}{2\mathcal{J}}  G_{\beta}(3,3) + f_3 f_3^*  \frac{V_2}{2\mathcal{J}} \frac{V_2^*}{2\mathcal{J}}  G_{\beta}(2,2)     \nonumber\\
&-&   f_1\,f_3  \frac{V_2^*}{2\mathcal{J}}  G_{\beta}(1,2) -f_1\,  f_3^*   \frac{V_2}{2\mathcal{J}} G_{\beta}(2,1)     + f_3  \frac{V_1}{2\mathcal{J}}  \frac{V_2^*}{2\mathcal{J}}  G_{\beta}(3,2) \nonumber\\
&+&   f_3^*  \frac{V_2}{2\mathcal{J}}  \frac{V_1^*}{2\mathcal{J}}  G_{\beta}(2,3)  - f_1 \frac{V_1^*}{2\mathcal{J}}   G_{\beta}(1,3) -  f_1 \frac{ V_1}{2\mathcal{J}}   G_{\beta}(3,1)\Big],
 \label{SyyDSF}
\end{eqnarray}
where ``Im"  denotes taking the imaginary part of the function, the coefficient $f_1=(1-\varepsilon\cos(Qa))$,  $f_2=(1-e^{ \mathrm{i}Qa}) $, $f_3=(1+e^{ \mathrm{i}Qa}) $, $V_1=\mathcal{J}\varepsilon \left( 1+ e^{-2\mathrm{i}Qa}  \right)$ and $V_2=\mu_B g_{yy} H(\mathrm{i} - h_x)$,  and $*$ stands for the complex   conjugate.
The Green's function $G_{\alpha}(i,j)$ is defined  over the excited states (\ref{Syy_IP_end}), i.e.  $
G_{\alpha }(i,j)=\langle i | ( \omega-{\cal H} (Q)+\mathrm{i}\eta  )^{-1} |j \rangle$. 
Where  $|  i \rangle$ denotes the excited states of different length  domain walls, and 
 $\eta\rightarrow+0 $ is the broadening parameter, which is related to the instrumental energy resolution.
 Domain walls act as source vectors and generate the low-energy spectral response via Green’s functions, accounting for scattering by long domain walls, see Fig. S3  in SM \cite{SM}.
 This means that the local probe has a dominant direct overlap with the source states generated on short domain walls. 
 The results in  (\ref{SxxDSF}) and (\ref{SyyDSF}) can be used for neutron scattering measurements at a general Miller-index wave vector  $Q=h a^* + k b^* + l c^*$, where $a^*, b^*, c^*$ are reciprocal lattice vectors. 
A transition contributes to the dynamical structure factor only if the center‑of‑mass wave vector $k$ of the excited state is equal to the wave vector $Q$, up to an additive reciprocal lattice vector.

\begin{figure}[h]
  \centering
  \includegraphics[width=6cm]{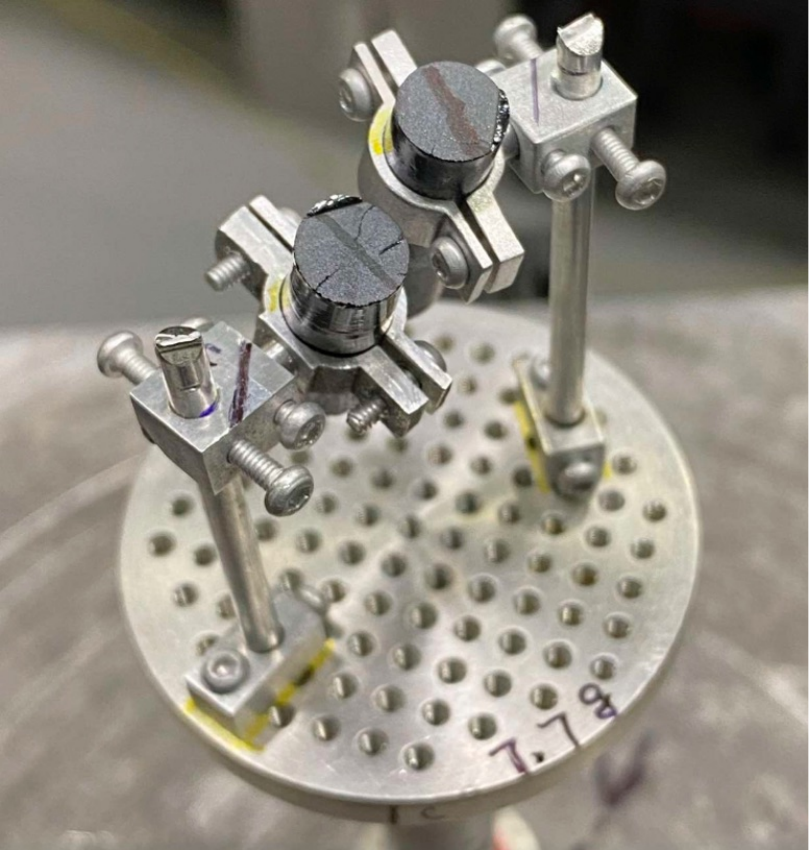}\\
  \caption{The sample used for triple-axis neutron spectroscopy, containing 2 cylindrical single crystal rods coaligned in the h0l scattering plane. }\label{SCVO-CTAX}
\end{figure}


\subsection{Sample Preparation and Inelastic Neutron Experiment}\label{secA1}
Polycrystalline SrCo$_2$V$_2$O$_8$ was synthesized by solid-state reaction.
SrCO$_3$, CoC$_2$O$_4\cdot$2H$_2$O and V$_2$O$_5$ were mixed in an argon glovebox and heated in air with intermediate grindings, yielding high-purity powder. 
Single crystals were grown using the floating zone method \cite{Phys.Rev.B103.144405.2021}.
Polycrystalline rods were prepared by cold isostatic pressing and pre-annealed at 1000$^\circ$C.
Crystal growth was performed in an O$_2$/Ar atmosphere with counter-rotation at slow rates, producing large cylindrical single crystals up to 10~cm in length. 
Neutron Laue diffraction confirmed the as-grown SrCo$_2$V$_2$O$_8$ crystals to be single-domain.

%
The inelastic neutron scattering experiments under transverse magnetic field were conducted on the cold neutron triple-axis spectrometer CTAX at High Flux Isotope Reactor (HFIR).
A $7.7$-g SrCo$_2$V$_2$O$_8$ single crystal was aligned in the \textit{h0l} scattering plane, with the magnetic field applied along the crystallographic \textit{b} direction (Fig.~\ref{SCVO-CTAX}).
To maintain consistent acquisition conditions, all field-dependent spectra were collected at 1.5 K using the same sample alignment and spectrometer configuration. A vertical-focusing pyrolytic graphite monochromator and analyzer were used with a fixed final neutron energy of 4~meV. Statistical uncertainties were determined from neutron counting statistics.

\backmatter

\bmhead{Supplementary information}

The Supplemental Material provides detailed calculations of the dynamical structure factors for the quasi-1D antiferromagnets SrCo${}_2$V$_2$O${}_8$ and BaCo${}_2$V$_2$O${}_8$.



\section*{Acknowledgements: }
A portion of this research used resources at the High Flux Isotope Reactor, a DOE Office of Science User Facility operated by Oak Ridge National Laboratory. The beam time was allocated to CTAX under proposal IPTS-29851. The authors thank Thierry Giamarchi, Changrim Ahn, Andreas Kl\"{u}per, Haiyuan Zou, Zhensheng Yuan for helpful discussions. 




\section*{Declarations}


\begin{itemize}

\item Funding: 
We  acknowledge support from the Natural Science Foundation of China (NSFC) key grants, No. U25D8013,  No. 92365202,  No. 12465001 and the Innovation Program for Quantum Science and Technology Grant No.  2021ZD0302000 and 2023ZD0300404.
We acknowledge partial support from the National Key R\&D Program of China under Grant No. 2022YFA1404104.
The work at Fudan University was supported by the Key Program of the National Natural Science Foundation of China (12234006), Quantum Science and Technology-National Science and Technology Major Project, China (2024ZD0300100), the National Key R\&D Program of China (2022YFA1403202), and the Shanghai Municipal Science and Technology Project (2019SHZDZX01, 25DZ3008100).



\item Author contributions:
F.Y.L., X.Z.,  T.H., and J.Z. built the experimental setup,
performed the measurements, and analyzed data. F.K.W. and
S.J.J. performed the modeling of the experimental data and
the theoretical calculations.   J.Z.  and  X.W.G. initiated this research. All work was supervised by X.W.G., H.Q.L. and J.Z.
All authors discussed the results and contributed to the
manuscript. 
\item Competing interests:  The authors declare no
competing interests. 
\item 
Data and materials availability: All data
needed to evaluate the conclusions in the paper are archived on
Zenodo at https://doi.org/10.5281/zenodo.25557362.

\end{itemize}

\noindent

\clearpage\newpage
\setcounter{figure}{0}
\setcounter{table}{0}
\setcounter{equation}{0}
\def\thefigure{S\arabic{figure}}
\def\thetable{S\arabic{table}}
\def\theequation{S\arabic{equation}}
\setcounter{page}{1}
\pagestyle{plain}


\section*{Supplemental Material:Confined spin-kink spectra in quasi-one-dimensional antiferromagnets SrCo$_{2}$V$_{2}$O$_{8}$ and BaCo$_{2}$V$_{2}$O$_{8}$}

In this Supplementary Material, we present detailed derivations of the key results reported in the main text.
\setcounter{equation}{0}
\setcounter{figure}{0}
\setcounter{table}{0}
\setcounter{page}{1}
\makeatletter
\renewcommand{\theequation}{S\arabic{equation}}
\renewcommand{\thefigure}{S\arabic{figure}}
\renewcommand{\bibnumfmt}[1]{[#1]}
\renewcommand{\citenumfont}[1]{#1}


\section{Calculation of non-zero matrix elements}
We first compute the excitation energy of Hamiltonian (1) from the main text for excited states.
In the Methods section, we described many‑body degenerate perturbation theory, i.e. the projected two-domain-wall framework  \cite{Prog.Theor.Phys.63.743.1980}.
We  presented  the spin-wave and multiple-magnon bound states with total spin $1$ or $0$  in series $\bar{a}$, see Eqs (5) and (6) in the main text. 
Here we first present spin‑wave and multiple‑magnon bound states with total spin $-1$ or $0$ within the series  $\bar{b}$  base, namely,
\begin{eqnarray}
|2\nu-1,k\rangle_{\bar{b}} &=& \sqrt{\frac{2}{N}}\sum_{j}e^{\mathrm{i} kR_j} S_{j}^{-} \prod_{\gamma=1}^{\nu-1} (S_{j+2\gamma-1}^{+}S_{j+2\gamma}^{-} ) |\Psi_{Neel1}\rangle,\nonumber\\
&=& \sqrt{\frac{2}{N}}\sum_{j}e^{\mathrm{i} kR_j} |\phi_{2\nu-1}(j)\rangle_{\bar{b}}, \nu=1,2,\cdots,N/2, \\
|2\nu,k\rangle_{\bar{b}} &=& \sqrt{\frac{2}{N}}\sum_{j}e^{\mathrm{i} kR_j} \prod_{\gamma=0}^{\nu-1}(S_{j+2\gamma}^{-}S_{j+2\gamma+1}^{+}) |\Psi_{Neel1}\rangle, \nonumber\\
&=& \sqrt{\frac{2}{N}}\sum_{j}e^{\mathrm{i} kR_j} |\phi_{2\nu}(j)\rangle_{\bar{b}}, \nu=1,2,\cdots,N/2-1.\label{Excited-b}
\end{eqnarray}

Using  the degenerate first excited states $|j,k\rangle_{\bar{a},\bar{b}}$, we then obtain 
\begin{eqnarray}
\mathcal{H} |j,k\rangle_{\bar{a}}
&=& ( \mathcal{J}  +    j \mu_B g_{z} H' -\mathcal{J}N/4 - \mu_B g_{z} H'N/2) |j,k\rangle_{\bar{a}} \nonumber\\
&+& \frac{V_1}{2}  |  j-2,k\rangle_{\bar{a}} + \frac{V_1^*}{2}  |  j+2,k\rangle_{\bar{a}}  \nonumber\\
&+&  e^{\mathrm{i}\pi  j} \frac{V_2}{2} |  j-1,k\rangle_{\bar{a}} 
+ e^{\mathrm{i}\pi(  j+1)} \frac{V_2^*}{2} |  j+1,k\rangle_{\bar{a}} \nonumber\\
&-& \frac{V_2}{2} e^{-\mathrm{i}ka} |  j-1,k\rangle_{\bar{b}} 
+  \frac{V_2^*}{2} e^{\mathrm{i}ka} |  j+1,k\rangle_{\bar{b}},
\end{eqnarray} 
and
\begin{eqnarray}
\mathcal{H} |j,k\rangle_{\bar{b}}
&=& (\mathcal{J}    +      j \mu_B g_{z} H'  -\mathcal{J}N/4 - \mu_B g_{z} H'N/2) |j,k\rangle_{\bar{b}} \nonumber\\
&+& \frac{V_1}{2}  |  j-2,k\rangle_{\bar{b}} + \frac{V_1^*}{2}  |  j+2,k\rangle_{\bar{b}} \nonumber\\
&+&  \frac{V_2}{2} e^{-\mathrm{i}ka} |  j-1,k\rangle_{\bar{a}} 
 - \frac{V_2^{*}}{2} e^{\mathrm{i}ka} |  j+1,k\rangle_{\bar{a}} \nonumber\\
&+& e^{\mathrm{i}\pi(  j+1)}\frac{V_2}{2} |  j-1,k\rangle_{\bar{b}} 
+ e^{\mathrm{i}\pi  j} \frac{V_2^*}{2} |  j+1,k\rangle_{\bar{b}}.
\end{eqnarray}

It turns out that the following bases are convenient for performing the calculation of the two transverse dynamical correlation functions, namely, 
\begin{eqnarray}
|   j,k \rangle_{\alpha } = \frac{1}{\sqrt{2}}\left( \left|   j,k \rangle_{\bar{a}} + {e}^{\mathrm{i}\pi \left(   j + 1 \right) }\right|   j,k \rangle_{\bar{b}}\right) ,
~~~  j=1,2,3,\cdots,N-1,
\end{eqnarray}
for the dynamical structure factor  $S_{xx}(Q,\omega) $
and
\begin{eqnarray}
|   j,k \rangle_{\beta } = \frac{1}{\sqrt{2}}\left( \left|    j,k \rangle_{\bar{a}} + {e}^{\mathrm{i}\pi   j} \right|   j,k \rangle_{\bar{b}}\right) , ~~~  j=1,2,3,\cdots,N-1,
\end{eqnarray}
for the dynamical structure factor $S_{yy}(\omega,Q)$, respectively. 

It follows that 
\begin{eqnarray}
&& \mathcal{H} |   j,k \rangle _{\alpha} 
= ( \mathcal{J}   +    j \mu_B g_{z} H' -\mathcal{J}N/4 - \mu_B g_{z} H'N/2) |   j,k \rangle_{\alpha } \nonumber\\
&+& \frac{V_1}{2}   |   j-2,k \rangle_{\alpha }
 + \frac{V_1^*}{2}    |   j+2,k \rangle_{\alpha }  \nonumber\\
&+&  \left( 1-e^{-\mathrm{i}ka} \right) \frac{V_2}{2}  e^{\mathrm{i}\pi  j}  |   j-1,k \rangle_{\alpha }
-  \left( 1-e^{\mathrm{i}ka} \right) \frac{V_2^*}{2} e^{\mathrm{i}\pi(  j+2)} |   j+1,k \rangle_{\alpha },
\end{eqnarray}
and
\begin{eqnarray}
&& \mathcal{H} |   j,k \rangle _{\beta} 
= ( \mathcal{J}   +    j \mu_B g_{z} H' -\mathcal{J}N/4 - \mu_B g_{z} H'N/2) |   j,k \rangle_{\beta } \nonumber\\
&+& \frac{V_1}{2}  |   j-2,k \rangle_{\beta }
+ \frac{V_1^*}{2}  |   j+2,k \rangle_{\beta } \nonumber\\
&+& \left( 1+e^{-\mathrm{i}ka} \right) \frac{V_2}{2}  e^{\mathrm{i}\pi   j }  |   j-1,k \rangle_{\beta }
-  \left( 1+e^{\mathrm{i}ka} \right)  \frac{V_2^*}{2} e^{\mathrm{i}\pi (  j+2)} |   j+1,k \rangle_{\beta }.
\end{eqnarray}

Moreover, it is  straightforward to determine all non-zero matrix elements of $ \mathcal{H} $, which are given explicitly  by 
\begin{eqnarray}
 {}_{\alpha} \langle  j,k | \mathcal{H} |   j,k \rangle _{\alpha} 
&= & \mathcal{J}   +    j \mu_B g_{z} H'  , ~~~j=1,2,3,\cdots,N-1,\label{effect-H1} \\
{}_{\alpha} \langle  j-2,k | \mathcal{H} |   j,k \rangle _{\alpha} 
&=& \frac{V_1}{2}   , ~~~j=3,\cdots,N-1,\\
 {}_{\alpha} \langle  j,k | \mathcal{H} |   j-2,k \rangle _{\alpha} 
&=& \frac{V_1^*}{2}   , ~~~j=3,\cdots,N-1,\\
 {}_{\alpha} \langle  j-1,k | \mathcal{H} |   j,k \rangle _{\alpha} 
&=&  \left( 1-e^{-\mathrm{i}ka} \right) \frac{V_2}{2}  e^{\mathrm{i}\pi  j}   , ~~~j=2,\cdots,N-1,\\ 
 {}_{\alpha} \langle  j,k | \mathcal{H} |   j-1,k \rangle _{\alpha} 
&=&  \left( 1-e^{\mathrm{i}ka} \right) \frac{V_2^*}{2}  e^{-\mathrm{i}\pi  j}   , ~~~j=2,\cdots,N-1,\\
 {}_{\beta} \langle  j,k | \mathcal{H} |   j,k \rangle _{\beta} 
&=&  \mathcal{J}   +    j \mu_B g_{z} H' ,~~~j=1,2,3,\cdots,N-1,\\
{}_{\beta} \langle  j-2,k | \mathcal{H} |   j,k \rangle _{\beta} 
&=& \frac{V_1}{2} ,~~~j=3,4,\cdots,N-1, \\
 {}_{\beta} \langle  j,k | \mathcal{H} |   j-2,k \rangle _{\beta} 
&=& \frac{V_1^*}{2} ,~~~j=3,4,\cdots,N-1.\\
 {}_{\beta} \langle  j-1,k | \mathcal{H} |   j,k \rangle _{\beta} 
&=&  \left( 1+e^{-\mathrm{i}ka} \right) \frac{V_2}{2}  e^{\mathrm{i}\pi   j }  ,~~~j=2,3,\cdots,N-1, \\
 {}_{\beta} \langle  j,k | \mathcal{H} |   j-1,k \rangle _{\beta} 
&=&  \left( 1+e^{\mathrm{i}ka} \right) \frac{V_2^*}{2}  e^{-\mathrm{i}\pi   j }  ,~~~j=2,3,\cdots,N-1.\label{effect-H-f}
\end{eqnarray}
The diagonal energies are measured relative to the
N\'{e}el- state energy.

%
It is worth to  noting that the exponent in $V_1=\mathcal{J}\varepsilon \left( 1+ e^{-2\mathrm{i}ka}  \right)$  carries a phase factor of $2,$ and that $V_2=\mu_B g_{yy} H(\mathrm{i} - h_x)$ does not depend on $k$, we then find 
\begin{eqnarray}\label{HalphaHbeta}
 {}_{\alpha} \langle  j,k-\pi/a | \mathcal{H} |   j,k-\pi/a \rangle _{\alpha} 
&=&  {}_{\beta} \langle  j,k | \mathcal{H} |   j,k \rangle _{\beta} , \nonumber\\
 {}_{\alpha} \langle  j-2,k-\pi/a | \mathcal{H} |   j,k-\pi/a \rangle _{\alpha} 
&=& {}_{\beta} \langle  j-2,k | \mathcal{H} |   j,k \rangle _{\beta}, \nonumber\\
 {}_{\alpha} \langle  j-1,k-\pi/a | \mathcal{H} |   j,k-\pi/a \rangle _{\alpha}
&=&{}_{\beta} \langle  j-1,k | \mathcal{H} |   j,k \rangle _{\beta}.
\end{eqnarray}
For the two bases, we have $\mid j,k+\pi \rangle _\alpha =-\mid j,k\rangle _\beta$,  based on which the effective projection Hamiltonian ${\cal H}_{\beta } (k)={\cal H}_{\alpha}  (k-\pi)$.

In  the end of this section, we further provide an analysis on  the four-period term contribution. 
It is zero when the system size is an integer multiple of $4$.
We note that $\cos\left(\pi\frac{2n-1}{4}\right)=\frac{\sqrt{2}}{2}(-1)^{\lfloor n/2 \rfloor}$. Here $\lfloor  \rfloor$ denotes the floor function.
We first calculate
\begin{eqnarray}
&& \langle \Psi_{Neel1} | H_{z}|\Psi_{Neel1}\rangle \nonumber\\
&& = \langle \Psi_{Neel1} | [- \frac{\sqrt{2}}{2} \mu_B g_{yy} H h_z \sum_{n=1}^{N}  (-1)^{\lfloor n/2 \rfloor} S_n^z ]|\Psi_{Neel1}\rangle \nonumber\\
&&=- \frac{\sqrt{2}}{2} \mu_B g_{yy} H h_z \sum_{n=1}^{N}   \langle \downarrow\uparrow\downarrow\uparrow\downarrow\cdots\downarrow\uparrow | (-1)^{\lfloor n/2 \rfloor} S_n^z  |\downarrow\uparrow\downarrow\uparrow\downarrow\cdots\downarrow\uparrow\rangle \nonumber\\
&&=- \frac{\sqrt{2}}{4} \mu_B g_{yy} H h_z \sum_{n=1}^{N}   (-1)^{\lfloor n/2 \rfloor} (-1)^n \nonumber\\
&&=- \frac{\sqrt{2}}{4} \mu_B g_{yy} H h_z \sum_{n=1}^{N}   (-1)^{\lfloor n/2 +n\rfloor}.
\end{eqnarray}
When $N$ is a positive integer multiple of 4, one can obtain $\sum_{n=1}^{N}   (-1)^{\lfloor n/2 +n\rfloor}=-1-1+1+1-1-1+1+1+\cdots-1-1+1+1-1-1+1+1=0$, we have
\begin{eqnarray}
\langle \Psi_{Neel1} | H_{z}|\Psi_{Neel1}\rangle=0.
\end{eqnarray}

Now, we calculate ${}_{\bar{a}}\langle 2\nu-1,k | H_{z}  |2\nu-1,k\rangle_{\bar{a}}$. By using
\begin{eqnarray}
 |2\nu-1,k\rangle_{\bar{a}} &=& \sqrt{\frac{2}{N}}\sum_{j}e^{\mathrm{i} kR_j} S_{j}^{+} \prod_{\gamma=1}^{\nu-1} (S_{j+2\gamma-1}^{-}S_{j+2\gamma}^{+} ) |\Psi_{Neel1}\rangle,\\
{}_{\bar{a}}\langle 2\nu-1,k | &=& \sqrt{\frac{2}{N}}\sum_{l}e^{-\mathrm{i} kR_l} \langle\Psi_{Neel1}| S_{l}^{-} \prod_{\beta=1}^{\nu-1} (S_{l+2\beta-1}^{+}S_{l+2\beta}^{-} ),
\end{eqnarray}
we have
\begin{eqnarray}
&& {}_{\bar{a}}\langle 2\nu-1,k | H_{z}  |2\nu-1,k\rangle_{\bar{a}} \nonumber\\
&&= {}_{\bar{a}}\langle 2\nu-1,k |  \left[ - \frac{\sqrt{2}}{2} \mu_B g_{yy} H h_z  \sum_n (-1)^{\lfloor n/2 \rfloor} S_n^z \right] |2\nu-1,k\rangle_{\bar{a}}  \nonumber\\
&&=  - \frac{\sqrt{2}}{2} \mu_B g_{yy} H h_z
\sqrt{\frac{2}{N}}\sum_{l}e^{-\mathrm{i} kR_l} \langle\Psi_{Neel1}| S_{l}^{-} \prod_{\beta=1}^{\nu-1} (S_{l+2\beta-1}^{+}S_{l+2\beta}^{-} )
   \sum_n (-1)^{\lfloor n/2 \rfloor} S_n^z \nonumber\\
&&\times   \sqrt{\frac{2}{N}}\sum_{j}e^{\mathrm{i} kR_j} S_{j}^{+} \prod_{\gamma=1}^{\nu-1} (S_{j+2\gamma-1}^{-}S_{j+2\gamma}^{+} ) |\Psi_{Neel1}\rangle \nonumber\\
&&=  - \frac{\sqrt{2}}{2} \mu_B g_{yy} H h_z
\frac{2}{N} \sum_{j} \sum_n  \langle\Psi_{Neel1}| S_{j}^{-}  \prod_{\beta=1}^{\nu-1} (S_{j+2\beta-1}^{+}S_{j+2\beta}^{-} )
   (-1)^{\lfloor n/2 \rfloor} S_n^z \nonumber\\
&&\times  S_{j}^{+} \prod_{\gamma=1}^{\nu-1} (S_{j+2\gamma-1}^{-}S_{j+2\gamma}^{+} ) |\Psi_{Neel1}\rangle  \nonumber\\
&&=  - \frac{\sqrt{2}}{2} \mu_B g_{yy} H h_z
\frac{2}{N} \sum_{j=1,3} \sum_{n}  \langle\Psi_{Neel1}| S_{j}^{-}  \prod_{\beta=1}^{\nu-1} (S_{j+2\beta-1}^{+}S_{j+2\beta}^{-} )
   (-1)^{\lfloor n/2 \rfloor} S_n^z \nonumber\\
&&\times  S_{j}^{+} \prod_{\gamma=1}^{\nu-1} (S_{j+2\gamma-1}^{-}S_{j+2\gamma}^{+} ) |\Psi_{Neel1}\rangle  \nonumber\\
&&  - \frac{\sqrt{2}}{2} \mu_B g_{yy} H h_z
\frac{2}{N} \sum_{j=5,7} \sum_{n}  \langle\Psi_{Neel1}| S_{j}^{-}  \prod_{\beta=1}^{\nu-1} (S_{j+2\beta-1}^{+}S_{j+2\beta}^{-} )
   (-1)^{\lfloor n/2 \rfloor} S_n^z \nonumber\\
&&\times  S_{j}^{+} \prod_{\gamma=1}^{\nu-1} (S_{j+2\gamma-1}^{-}S_{j+2\gamma}^{+} ) |\Psi_{Neel1}\rangle  \nonumber\\
&&  - \frac{\sqrt{2}}{2} \mu_B g_{yy} H h_z
\frac{2}{N} \sum_{j=9,11} \sum_{n}  \langle\Psi_{Neel1}| S_{j}^{-}  \prod_{\beta=1}^{\nu-1} (S_{j+2\beta-1}^{+}S_{j+2\beta}^{-} )
   (-1)^{\lfloor n/2 \rfloor} S_n^z \nonumber\\
&&\times  S_{j}^{+} \prod_{\gamma=1}^{\nu-1} (S_{j+2\gamma-1}^{-}S_{j+2\gamma}^{+} ) |\Psi_{Neel1}\rangle  \nonumber\\
&&+\cdots\nonumber\\
&&= 0+0+0+0+\cdots=0.
\end{eqnarray}
Then, we get
\begin{eqnarray}
{}_{\bar{a}}\langle 2\nu-1,k | H_{z}  |2\nu-1,k\rangle_{\bar{a}} - \langle \Psi_{Neel1} |H_{z}|\Psi_{Neel1}\rangle = 0.
\end{eqnarray}
Other matrix elements of $H_{z}$ can be obtained by the same calculation. We list the results as follows:
\begin{eqnarray}
\label{elements-Hz-0p} {}_{\bar{a}}\langle 2\nu,k | H_{z}  |2\nu,k \rangle_{\bar{a}} - \langle \Psi_{Neel1} |H_{z}|\Psi_{Neel1}\rangle &=& 0 , \\
\label{elements-Hz-n1} {}_{\bar{b}}\langle 2\nu-1,k | H_{z}  |2\nu-1,k\rangle_{\bar{b}} - \langle \Psi_{Neel1} |H_{z}|\Psi_{Neel1}\rangle &=& 0, \\
\label{elements-Hz-0}  {}_{\bar{b}}\langle 2\nu,k | H_{z}  |2\nu,k \rangle_{\bar{b}} - \langle \Psi_{Neel1} |H_{z}|\Psi_{Neel1}\rangle &=& 0.
\end{eqnarray}

\section{Dynamical structure factor}

At $T = 0K$,  the transverse $S_{\gamma\gamma}(Q, \omega)$ is written as
\begin{eqnarray}
S_{\gamma\gamma} (\omega,Q) = \int_{-\infty }^{\infty}\frac{dt}{2\pi}\langle S_{-Q}^\alpha (0) S_Q^\alpha (t)  \rangle= \sum_{f} |\langle f|S_Q^\gamma|g\rangle|^2 \delta(\omega-E_f+E_g)
\end{eqnarray}
with $\gamma=x~\mathrm{or}~y$. Where  $|g\rangle$ is the ground state and $|f\rangle$ is an excited state connected by $S_Q^{\gamma}$.

\subsection{Dynamical structure factor $S_{xx}(Q, \omega)$}
By definition, the dynamical structure factor 
\begin{eqnarray}
S_{Q}^{x} =N^{-1/2}\sum_{l}e^{\mathrm{i}QR_l}S_{l}^{x}
=\frac{1}{2} N^{-1/2} \sum_{l} e^{\mathrm{i}QR_l} (S_{l}^{+}+S_{l}^{-})
= \frac{1}{2} S_{Q}^{+}+ \frac{1}{2} S_{Q}^{-}. \label{Sxx-Q} 
\end{eqnarray}
Up to the first order, we choose one of  the ground state with N\'{e}el  state 
\begin{eqnarray}
|g\rangle \simeq |\Psi_{Neel1}\rangle-\frac{1}{\mathcal{J}} H_{xy} |\Psi_{Neel1}\rangle
-\frac{1}{\mathcal{J}}  H_{x} |\Psi_{Neel1}\rangle
-\frac{1}{\mathcal{J}} H_{y} |\Psi_{Neel1}\rangle.
\end{eqnarray}
We can obtain the following result 
\begin{eqnarray} \label{SQPg}
S_{Q}^{+}|g\rangle &\simeq&
\frac{1}{\sqrt{2}}(1-\varepsilon\cos(Qa)) |1,Q\rangle_{\bar{a}} - \frac{1}{2} \frac{1}{\sqrt{2}}\frac{V_1^*}{\mathcal{J}} |3,Q\rangle_{\bar{a}} \nonumber\\
&+& \frac{1}{\mathcal{J}} \frac{\mu_B g_{yy} H }{2\sqrt{2}} h_x  (  e^{\mathrm{i}Qa} |2,Q\rangle_{\bar{b}} + |2,Q\rangle_{\bar{a}}) \nonumber\\
&+& \frac{1}{\mathcal{J}} \frac{\mu_B g_{yy} H}{2\sqrt{2}}\mathrm{i}  (e^{\mathrm{i}Qa} |2,Q\rangle_{\bar{b}} +  |2,Q\rangle_{\bar{a}}),
\end{eqnarray}
and
\begin{eqnarray} \label{SQNg}
S_{Q}^{-}|g\rangle &\simeq&
\frac{1}{\sqrt{2}}(1-\varepsilon\cos(Qa)) |1,Q\rangle_{\bar{b}} - \frac{1}{2} \frac{1}{\sqrt{2}}\frac{V_1^*}{\mathcal{J}} |3,Q\rangle_{\bar{b}}  \nonumber\\
&-& \frac{1}{\mathcal{J}} \frac{\mu_B g_{yy} H }{2\sqrt{2}} h_x  (  e^{\mathrm{i}Qa} |2,Q\rangle_{\bar{a}}  + |2,Q\rangle_{\bar{b}} ) \nonumber\\
&-& \frac{1}{\mathcal{J}} \frac{\mu_B g_{yy} H}{2\sqrt{2}}\mathrm{i}  (e^{\mathrm{i}Qa}  |2,Q\rangle_{\bar{a}} +  |2,Q\rangle_{\bar{b}}).
\end{eqnarray}
It follows that 
\begin{eqnarray} 
 S_{Q}^{x} | g \rangle &\simeq&
\frac{1}{2} \Big[ 
(1-\varepsilon\cos(Qa))    |1,Q \rangle_{\alpha}  \nonumber\\
&-&    \frac{V_1^*}{2\mathcal{J}}    | 3,Q \rangle_{\alpha} -  \frac{V_2^*}{2\mathcal{J}} (1-e^{\mathrm{i}Qa})  | 2,Q \rangle_{\alpha} \label{S+}
 \Big]. 
\end{eqnarray}

Using   (\ref{Sxx-Q}) and (\ref{S+}), we present the  states  for the effective Hamiltonian (\ref{effect-H1})--(\ref{effect-H-f})
\begin{eqnarray}
|\lambda\rangle_{\alpha} = \sum_{j=1}^{N-1} \alpha_{j} | j,k \rangle_{\alpha}
\end{eqnarray}
with 
$\frac{1}{x+\mathrm{i}\eta}=\mathrm{P} \frac{1}{x} - \mathrm{i}\pi\delta(x)$,
we obtain the transverse dynamical structure 
\begin{eqnarray}\label{SxxDSF-SM}
S_{xx}(\omega,Q) 
&\simeq&
-\frac{1}{4\pi} \mathrm{Im}\Big[ 
 (1-\varepsilon\cos(Qa))^2   G_{\alpha}(1,1)
-    (1-\varepsilon\cos(Qa))   \frac{V_1^*}{2\mathcal{J}}   G_{\alpha}(1,3)  \nonumber\\
&-&   
  (1-\varepsilon\cos(Qa))  \frac{V_1}{2\mathcal{J}}   G_{\alpha}(3,1)
+    \frac{V_1}{2\mathcal{J}}   \frac{V_1^*}{2\mathcal{J}}  G_{\alpha}(3,3)   \nonumber\\
&-&   (1-\varepsilon\cos(Qa))  (1-e^{\mathrm{i}Qa})  \frac{V_2^*}{2\mathcal{J}}  G_{\alpha}(1,2) \nonumber\\
&-&  (1-\varepsilon\cos(Qa)) (1-e^{-\mathrm{i}Qa})  \frac{V_2}{2\mathcal{J}} G_{\alpha}(2,1)      \nonumber\\
&+&  (1-e^{\mathrm{i}Qa})   \frac{V_1}{2\mathcal{J}}  \frac{V_2^*}{2\mathcal{J}}  G_{\alpha}(3,2) \nonumber\\
&+&   (1-e^{-\mathrm{i}Qa})   \frac{V_2}{2\mathcal{J}}  \frac{V_1^*}{2\mathcal{J}}  G_{\alpha}(2,3) \nonumber\\
&+&   (1-e^{-\mathrm{i}Qa})  (1-e^{\mathrm{i}Qa})  \frac{V_2}{2\mathcal{J}} \frac{V_2^*}{2\mathcal{J}}  G_{\alpha}(2,2) 
 \Big],
\end{eqnarray}
where we denote the Green's function 
\begin{eqnarray}
G_{\alpha}(i,j)=\Big\langle i \Big|\frac{1}{\omega-{\cal H}_{\alpha}(Q)+\mathrm{i}\eta} \Big|j \Big\rangle,~\eta\rightarrow+0,
\end{eqnarray}
In the above equation, $\mathrm{Im}$ denotes  the imaginary part  of the function.

\subsection{Dynamical structure factor $S_{yy}(\omega,\tilde{Q})$}

By definition 
\begin{eqnarray}
S_{\tilde{Q}}^{y}=N^{-1/2}\sum_{l}e^{\mathrm{i}\tilde{Q}R_l}S_{l}^{y}
=\frac{1}{2\mathrm{i}} N^{-1/2} \sum_{l} e^{\mathrm{i}\tilde{Q}R_l} (S_{l}^{+}-S_{l}^{-})
= \frac{1}{2\mathrm{i}} S_{\tilde{Q}}^{+}- \frac{1}{2\mathrm{i}} S_{\tilde{Q}}^{-},
\end{eqnarray}
and using formulas (\ref{SQPg}) and (\ref{SQNg}), we obtain
\begin{eqnarray}
 S_{\tilde{Q} }^{y} | g \rangle &=&
\frac{1}{2\mathrm{i}} \Big[ (1-\varepsilon\cos(\tilde{Q}a))    | 1,\tilde{Q }\rangle_{\beta}  \nonumber\\
&-&  \frac{V_1^*}{2\mathcal{J}}    | 3,\tilde{Q} \rangle_{\beta}  -  \frac{V_2^*}{2\mathcal{J}} (1+e^{\mathrm{i}\tilde{Q}a})    | 2,\tilde{Q} \rangle_{\beta} 
 \Big].
\end{eqnarray}

By using the spin wave state  for the effective Hamiltonian (\ref{effect-H1})--(\ref{effect-H-f})
\begin{eqnarray}
|\lambda\rangle_{\beta} = \sum_{j=1}^{N-1} \beta_{j} | j,k \rangle_{\beta},
\end{eqnarray}
we get an explicit form of the transverse dynamical structure factor 
\begin{eqnarray}\label{SyyDSF-SM}
S_{yy}(\omega,\tilde{Q}) 
&\simeq&
-\frac{1}{4\pi} \mathrm{Im}\Big[ 
 (1-\varepsilon\cos(\tilde{Q}a))^2   G_{\beta}(1,1)
-    (1-\varepsilon\cos(\tilde{Q}a))   \frac{V_1^*}{2\mathcal{J}}   G_{\beta}(1,3)  \nonumber\\
&-&   
  (1-\varepsilon\cos(\tilde{Q}a))  \frac{V_1}{2\mathcal{J}}   G_{\beta}(3,1)
+    \frac{V_1}{2\mathcal{J}}   \frac{V_1^*}{2\mathcal{J}}  G_{\beta}(3,3)   \nonumber\\
&-&   (1-\varepsilon\cos(\tilde{Q}a))  (1+e^{\mathrm{i}\tilde{Q}a})  \frac{V_2^*}{2\mathcal{J}}  G_{\beta}(1,2) \nonumber\\
&-& (1-\varepsilon\cos(\tilde{Q}a)) (1+e^{-\mathrm{i}\tilde{Q}a})   \frac{V_2}{2\mathcal{J}} G_{\beta}(2,1)      \nonumber\\
&+&  (1+e^{\mathrm{i}\tilde{Q}a})   \frac{V_1}{2\mathcal{J}}  \frac{V_2^*}{2\mathcal{J}}  G_{\beta}(3,2) \nonumber\\
&+&   (1+e^{-\mathrm{i}\tilde{Q}a})   \frac{V_2}{2\mathcal{J}}  \frac{V_1^*}{2\mathcal{J}}  G_{\beta}(2,3)  \nonumber\\
&+&   (1+e^{-\mathrm{i}\tilde{Q}a})  (1+e^{\mathrm{i}\tilde{Q}a})  \frac{V_2}{2\mathcal{J}} \frac{V_2^*}{2\mathcal{J}}  G_{\beta}(2,2) 
 \Big],
\end{eqnarray}
where
\begin{eqnarray}\label{GF-beta}
G_{\beta}(i,j)=\Big\langle i \Big|\frac{1}{\omega-{\cal H}_{\beta }(\tilde{Q})+\mathrm{i}\eta} \Big|j \Big\rangle,~\eta\rightarrow+0. 
\end{eqnarray}

\begin{figure}[h]
  \centering
  \includegraphics[width=13cm]{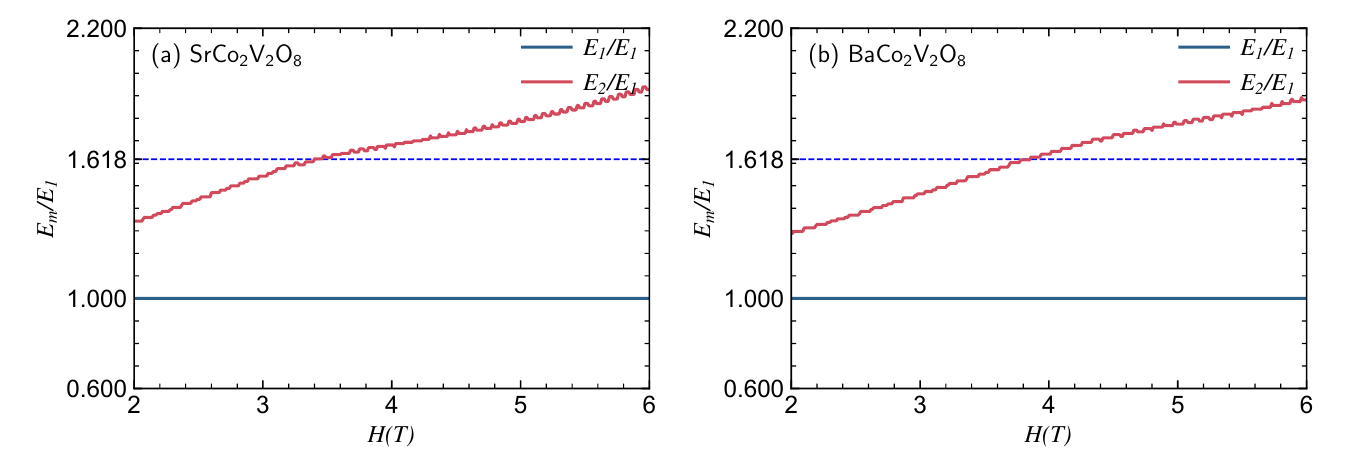}\\
  \caption{The mass  ratio between the two lightest  energy  modes  in Sr/BaCo$_2$V$_2$O$_8$ for different values of the magnetic field. The parameters are those discussed  in the text. }\label{SCVOandBCVO-E8-m2-m1-SM}
\end{figure}

\section{Interpretation of gold mean mass ratio and neutron scattering measurement}

In contrast to earlier studies of BaCo$_2$V$_2$O$_8$ \cite{Phys.Rev.Lett.127.077201.2021, Sci.Bull.69.2974.2024}, our approach enables a detailed investigation of how mass ratios, spectral weights, and line shapes vary with external magnetic fields, the anisotropy parameter and the interchain interaction strength.
In particular, the explicit expressions for the transverse dynamical structure factors Eqs (\ref{SxxDSF-SM}) and (\ref{SyyDSF-SM}),   or say Eqs. (11) and (12) in the main text,   uncover the microscopic origin of the massive excitation spectra.
We first investigate how the mass ratio of the two lightest excitations evolves with magnetic field $H$.
In Fig.~\ref{SCVOandBCVO-E8-m2-m1-SM}, we compare this leading‑order mass ratio for SrCo$_2$V$_2$O$_8$ and BaCo$_2$V$_2$O$_8$.

For SrCo$_2$V$_2$O$_8$,  the parameters are taken as $\mathcal{J} = 7.1\mathrm{meV}$, $\varepsilon = 0.454$, $g_{yy} = 3.59$, $h_x = 0.29$, $h_z = 0.14$, $g_{z} = 1$ and $\eta = \mathcal{J}/80$.
Figure~\ref{SCVOandBCVO-E8-m2-m1-SM} (a)  shows that the mass atio of the two lightest modes approaches to the gold mean  $1.618$ near a magnetic field of $3.4$ T.

For  BaCo$_2$V$_2$O$_8$, the parameters are taken as $\mathcal{J} = 5.8\mathrm{meV}$, $\varepsilon = 0.45$, $g_{yy} = 2.6$,  $h_x = 0.37$, $h_z = 0.14$, $g_{z} = 1$ and $\eta = \mathcal{J}/50$. 
Figure~\ref{SCVOandBCVO-E8-m2-m1-SM} (b) demonstrates that this mass ratio approaches  the gold mean $1.618$ at approximately $3.9$ T.
The values $H=3.4$ T and $3.9$ T of the magnetic field for the two compounds are in reasonable agreement with the experimental fields where the sharpest modes resemble the $E_8$ spectrum. 
Nevertheless, this golden‑mean mass ratio persists under spin‑kink confinement even when the spectrum does not display $E_8$ symmetry.
These findings provide important guidance for understanding confined spin kinks in real materials.

\begin{figure}[H]
  \centering
  \includegraphics[width=13cm]{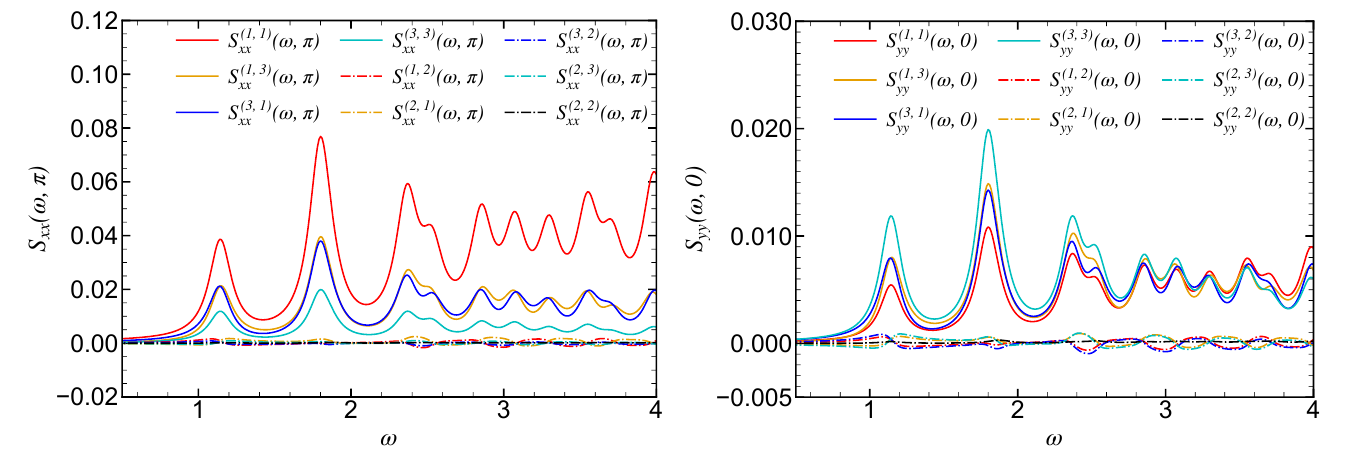}\\
  \caption{Contributions of the confined spin kinks in the dynamical structure factors $S_{xx}(\omega,Q)$ and $S_{yy}(\omega,\tilde{Q})$.  Here the parameters  set $\mathcal{J} = 7.1\mathrm{meV}$, $\varepsilon = 0.454$, $g_{yy} = 3.59$, $h_x = 0.29$, $h_z = 0.14$, $g_{z} = 1$, $\eta = \mathcal{J}/80$, $\mu_B H'=0.0096\mathcal{J}$  and $H=3\mathrm{T}$.  While we denote  $S_{xx}(\omega,Q)=S_{xx}^{(1,1)}(\omega,Q)+S_{xx}^{(1,3)}(\omega,Q)+S_{xx}^{(3,1)}(\omega,Q)+S_{xx}^{(3,3)}(\omega,Q)
  +S_{xx}^{(1,2)}(\omega,Q)+S_{xx}^{(2,1)}(\omega,Q)+S_{xx}^{(3,2)}(\omega,Q)+S_{xx}^{(2,3)}(\omega,Q)+S_{xx}^{(2,2)}(\omega,Q)$ 
  and  
  $S_{yy}(\omega,\tilde{Q})=S_{yy}^{(1,1)}(\omega,\tilde{Q})+S_{yy}^{(1,3)}(\omega,\tilde{Q})+S_{yy}^{(3,1)}(\omega,\tilde{Q})+S_{yy}^{(3,3)}(\omega,\tilde{Q})
  +S_{yy}^{(1,2)}(\omega,\tilde{Q})+S_{yy}^{(2,1)}(\omega,\tilde{Q})+S_{yy}^{(3,2)}(\omega,\tilde{Q})+S_{yy}^{(2,3)}(\omega,\tilde{Q})+S_{yy}^{(2,2)}(\omega,\tilde{Q})$.
  The dominated contributions come from the short lengths of domain-walls showed in the solid lines. 
  }\label{SCVO-GF}
\end{figure}

Equation~(\ref{SyyDSF-SM}) demonstrates that the dynamical structure factor is connected to the matrix elements of the Green’s function given in Eq.~(\ref{GF-beta}). In what follows, we analyze in detail how these Green’s‑function matrix elements contribute to the dynamical structure factor.
Fig.~\ref{SCVO-GF} illustrates the dominant contributions from short‑length domain walls to the dynamical structure factors within the degenerate manifold of the first excited state, for 
the total spin-$1$  and total spin-$-1$  subspaces of the quasi‑one‑dimensional magnet SrCo$_2$V$_2$O$_8$.
The peak positions of the spin dynamical structure factors $S_{xx}(\omega,\pi)$  and $S_{yy}(\omega,0)$  coincide.
This is mainly because the  momentum shift in $S_{yy}(\omega,Q-\pi)$ is caused by the choice of the vector  (\ref{Excited-b}), where we have the relation $\mid j,k+\pi \rangle _\alpha =-\mid j,k\rangle _\beta$,  based on which the effective projection Hamiltonian ${\cal H}_\beta (k)={\cal H}_\alpha  (k-\pi)$, see Eq. (\ref{HalphaHbeta}).
Nevertheless, their peak amplitudes and line shapes differ, i.e.,
\begin{eqnarray}
S_{xx}(\omega,\pi) \neq S_{yy}(\omega,0).
\end{eqnarray}
This observation can be directly confirmed  by comparing Eq. (\ref{SxxDSF-SM}) with Eq. (\ref{SyyDSF-SM}).
The projected resolvents share the same pole energies under the stated
momentum mapping, while their residues differ.

\begin{figure}[H]
  \centering
  \includegraphics[width=10cm]{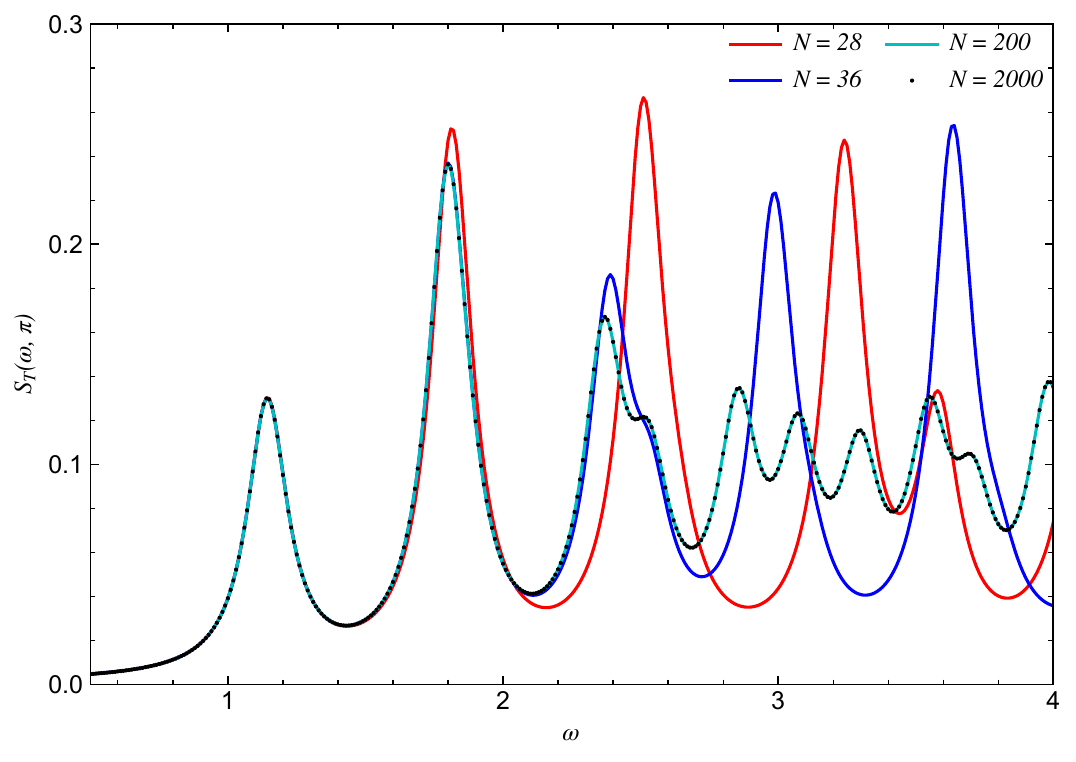}\\
  \caption{Finite-size effects for  the transverse dynamical structure factor (\ref{Sxx+Syy-SM}).   The parameters $\mathcal{J} = 7.1\mathrm{meV}$, $\varepsilon = 0.454$, $g_{yy} = 3.59$, $h_x = 0.29$, $h_z = 0.14$, $g_{z} = 1$, $\eta = \mathcal{J}/80$, $\mu_B H'=0.0096\mathcal{J}$  and $H=3\mathrm{T}$. }\label{SCVO-N28-2000}
\end{figure}

Furthermore, we investigate the influence of system sizes on the dynamical structure factor 
\begin{eqnarray}
S_{T}(\omega, Q)=w_{xx}S_{xx}(\omega,Q) + w_{yy}S_{yy}(\omega,\pi-Q). \label{Sxx+Syy-SM}
\end{eqnarray}
Fig.~\ref{SCVO-N28-2000}  shows the transverse  dynamical structure factor  (\ref{Sxx+Syy-SM})  for  different numbers of truncation sizes.
$S_{T}(\omega, Q)$ for $N=200$ and  $N=2000$  are in good  agreement.
It is worth to noting that the first two peaks in the $N=36$  curve essentially match those for $N=2000$. 
By contrast, only the first peak of the $N=28$  curve agrees well with its $N=2000$  counterpart.
This indicates that low‑energy excitations are predominantly associated with short‑length magnon bound states.
Sources  in the transverse DSFs   reside only directly at the lengths of domain walls  $i,j =1,2,3$, which does  not  imply that Green’s function propagation is restricted to these lengths. 
For example, $G(1,1)$ can propagate over arbitrarily long intervals before returning. 
The cutoff dependence in Fig. (\ref{SCVO-N28-2000}) instead indicates that some peaks are sensitive to longer lengths of domain walls. 

\begin{figure}[ht]
  \centering
  \includegraphics[width=10cm]{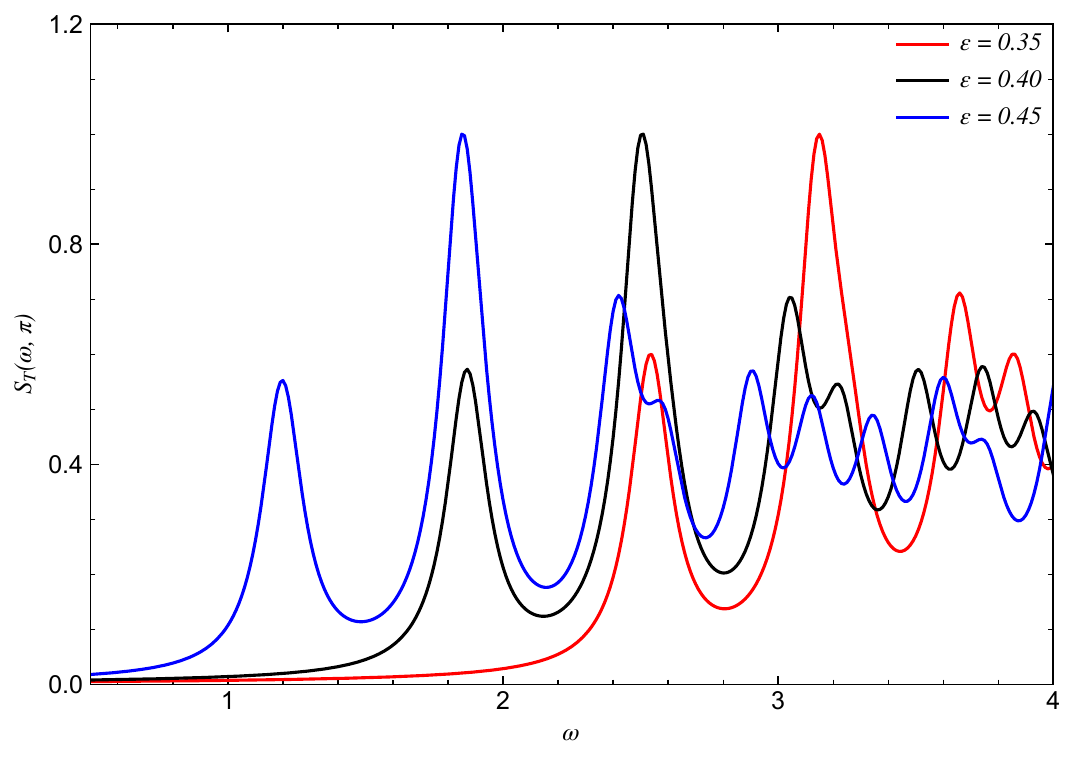}\\
  \caption{The transverse dynamical structure factor for different values of the anisotropic paramter. The system  parameters set $\mathcal{J} = 7.1\mathrm{meV}$, $g_{yy} = 3.59$, $h_x = 0.29$, $h_z = 0.14$, $g_{z} = 1$, $\eta = \mathcal{J}/80$, $\mu_B H'=0.0096\mathcal{J}$ and $H=3\mathrm{T}$.}\label{SCVO-epsion}
\end{figure}

We further observe that the anisotropy parameter $\varepsilon$ in Hamiltonian~ (1) of the main text strongly influences the positions of the sharp modes in the dynamical structure factor.
Fig.~\ref{SCVO-epsion} illustrates that the magnitude of $\varepsilon$ primarily shifts the peak positions of the dynamical structure factor. Consequently, the mass ratios of higher‑energy excitation modes relative to the lightest mode are also modified by  the parameter $\varepsilon$.
Therefore, the presence of the anisotropy in the Hamiltonian~ (1) of the main text strongly influences the full realization of the $E_8$ spectrum. 

\begin{figure}[ht]
  \centering
  \includegraphics[width=13cm]{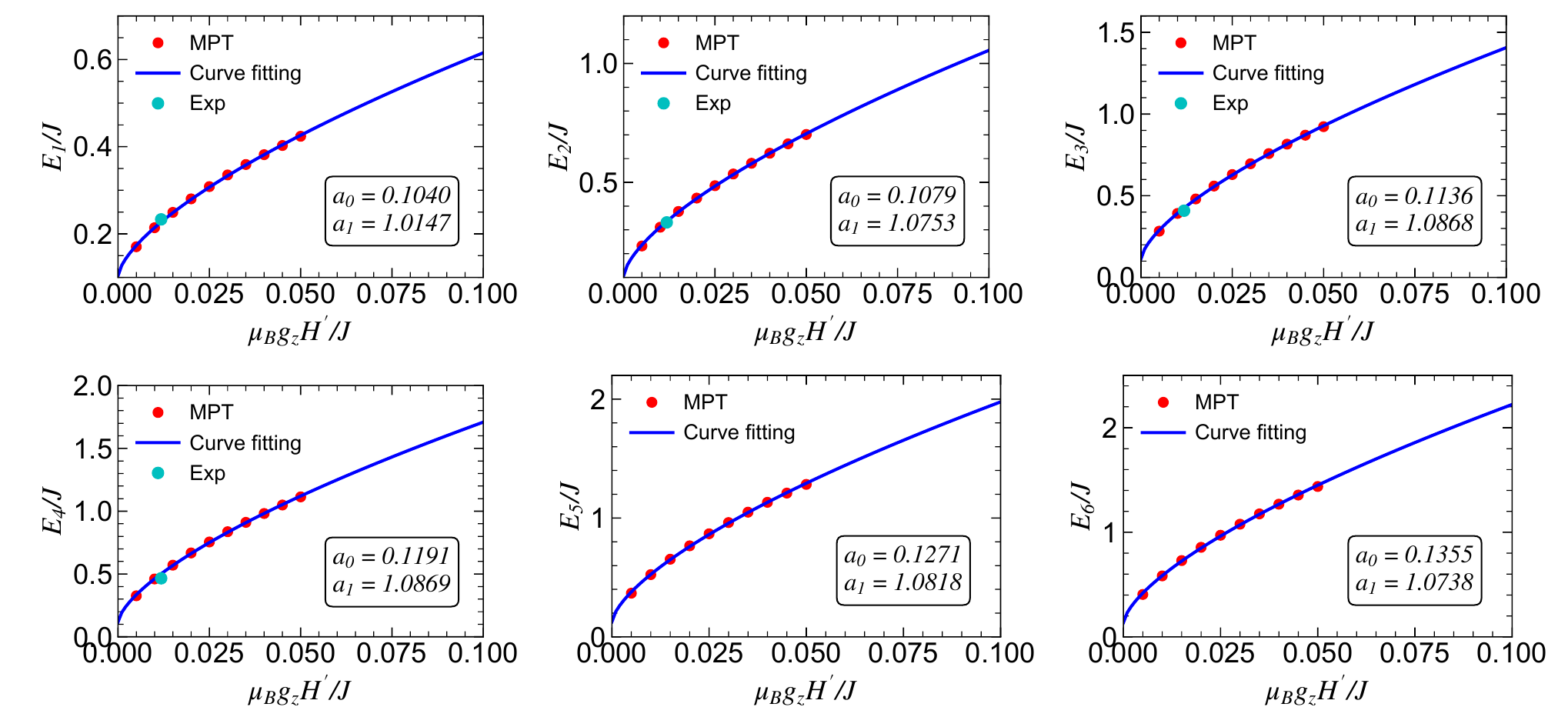}\\
  \caption{First $6$ excitation energies of bound states in SrCo$_2$V$_2$O$_8$. The excitation energies of confined spin kinks satisfy the universal scaling relation  Eq.~ \ref{Ej-hz-SM} provided that  $\alpha _0 $ and $\alpha_1$  are approximately  constants. The green stars denote the experimental data for different  energy peaks.  Here the parameters are given by the experimental setting: $\mathcal{J} = 7.1\mathrm{meV}$, $\varepsilon =0.454$, $g_{yy} = 3.59$, $h_x = 0.29$, $h_z = 0.14$, $g_{z} = 1$, $\eta = \mathcal{J}/80$ and $H=0\mathrm{T}$.}\label{SCVO-E1E2E3-SM}
\end{figure}
\begin{figure}[ht]
  \centering
  \includegraphics[width=13cm]{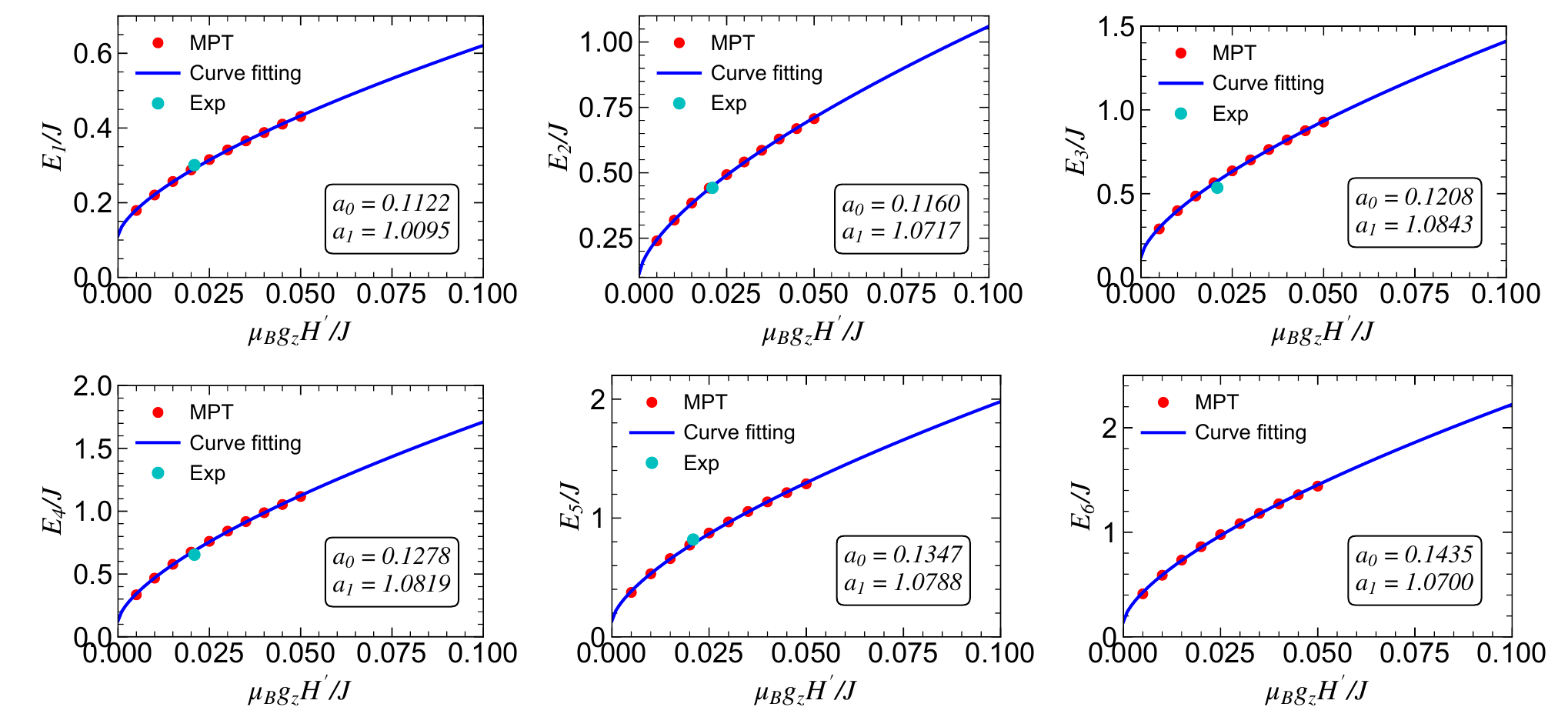}\\
  \caption{First $6$ excitation energies of bound states in BaCo$_2$V$_2$O$_8$. The excitation energies of confined spin kinks satisfy the universal scaling relation  Eq.~ \ref{Ej-hz-SM} provided that  $\alpha _0 $ and $\alpha_1$  are approximately  constants. The green stars denote the experimental data for different  energy peaks.  Here the parameters are given by the experimental setting: $\mathcal{J} = 5.8\mathrm{meV}$, $\varepsilon =0.45$, $g_{yy} = 2.6$, $h_x = 0.37$, $h_z = 0.14$, $g_{z} = 1$, $\eta = \mathcal{J}/50$ and $H=0\mathrm{T}$.}\label{BCVO-E1E2E3-SM}
\end{figure}

Finally, we discuss the excitation energies of magnon bound states in connection with solutions to the one‑dimensional Schrödinger equation investigated in \cite{Phys.Rev.B96.054423.2017}.
We consider the first $6$ excitation modes for the case of $H=0$. 
Energy  peaks in the dynamical structure factor satisfy the following relation
\begin{eqnarray}
E_j=2m_0 + z_j \hbar ^{\frac{2}{3} } \left( \frac{\lambda ^2}{\mu} \right)^{\frac{1}{3} } 
\end{eqnarray}
with $-z_j$ are the zero Airy function points, i.e. $Ai(-z_j) =0$.  
Where $\lambda =\left( \mu_B g_{z} H^{\prime} \right)/a_0$, $a_0$ is  the lattice constant, $m_0$ is the energy gap, $\mu$ is the reduced mass. 
To examine magnetic‑field effects, we  consider  the following relation 
\begin{eqnarray}
E_j=a_{0} +z_j a_{1} \left( \mu_B g_{z} H^{\prime} \right) ^{2/3}. \label{Ej-hz-SM}
\end{eqnarray}
For the first $6$ peaks, $z_j$ are given by  $z_j=2.34,\, 4.09, \, 5.52,\, 6.79,\, 7.94,\,9.02$ for $j=1,\ldots, 6$, respectively. 
The constants $a_{0}$ and $a_{1}$ are solely determined by the experimental setting \cite{Phys.Rev.B96.054423.2017}.
 Fig.~\ref{SCVO-E1E2E3-SM} and \ref{BCVO-E1E2E3-SM} show excellent  power law scaling behaviour  given by the excitation energy spectrum  (\ref{Ej-hz-SM}) for SrCo$_2$V$_2$O$_8$ and  BaCo$_2$V$_2$O$_8$, presenting the key signature  of massive excitations in confined spin‑kinks. 
Here, the best fit  of the spectrum relation (\ref{Ej-hz-SM}) indeed confirms that  $a_{0}$ and $a_{1}$  are more or less  unchanged in each compound. 
While the experimental data well locate on the curves of the power-law scaling function (\ref{Ej-hz-SM}). 
%

\begin{figure}[ht]
  \centering
  \includegraphics[width=11cm]{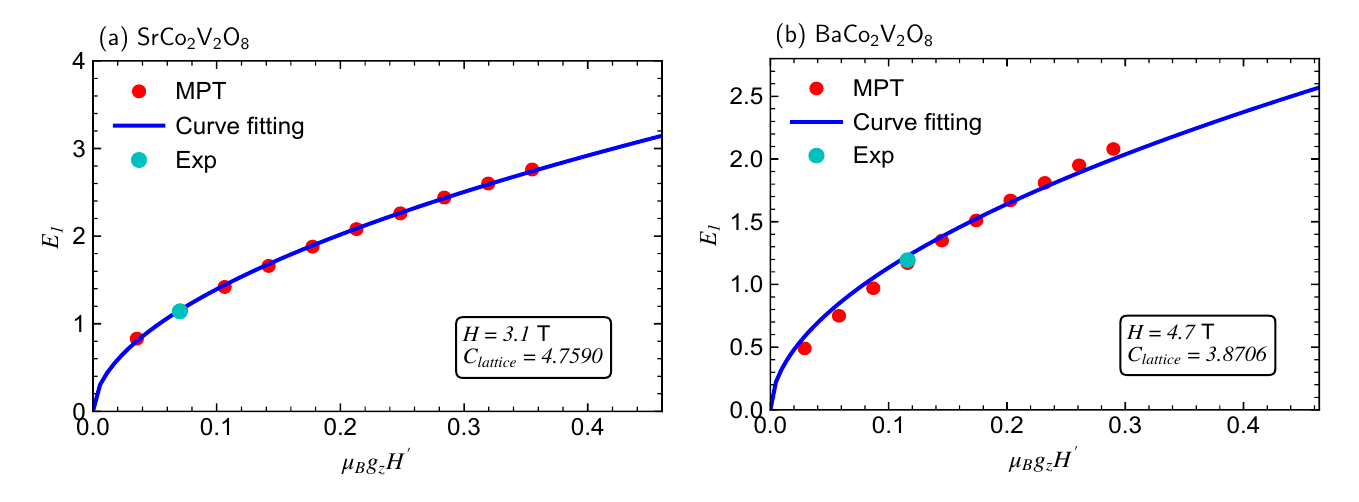}\\
  \caption{For SrCo$_2$V$_2$O$_8$, the first mass agrees with the quantum field theory prediction (\ref{first-mass}) using the experimental parameters from the main text:   $\mathcal{J} = 7.1\mathrm{meV}$, $\varepsilon =0.454$, $g_{yy} = 3.59$, $h_x = 0.29$, $h_z = 0.14$, $g_{z} = 1$, $\eta = \mathcal{J}/80$ and $H=3.1\mathrm{T}$.
   For BaCo$_2$V$_2$O$_8$, tthe first mass agrees with the quantum field theory prediction (\ref{first-mass}) using the experimental parameters from the main text:  $\mathcal{J} = 5.8\mathrm{meV}$, $\varepsilon =0.45$, $g_{yy} = 2.6$, $h_x = 0.37$, $h_z = 0.14$, $g_{z} = 1$, $\eta = \mathcal{J}/50$ and $H=4.7\mathrm{T}$. In both figures, red circles denote our theoretical calculations, blue solid lines show fits to the mass gap (\ref{first-mass}), and green stars mark the experimental mass-gap points.}\label{SCVO-BCVO-E1-SM}
\end{figure}

Based on the massive quantum field theory \cite{Int.J.Mod.Phys.A4.4235.1989},   the $E_8$ scaling limit of  the Ising universality class is described by the Ising conformal field theory perturbed by spin operator, i.e.
\begin{equation} 
{\cal A} ={\cal A}_{\rm CFT} +h \int d^2 x \sigma (x),
\end{equation} 
where the  operator $\sigma(x)$  and the field $h$ are the rescaled field theory version of the lattice magnetisation operator $\sigma^z$  and longitudinal magnetic field $H^{\prime} $, respectively.
The exact mass gap, i.e. the first mass is given by 
\begin{equation}
m_1 =C_{\rm lattice} |H^{\prime}|^{\frac{8}{15}}. \label{first-mass} 
\end{equation} 
Here the constant $C_{\rm lattice} =4.40490857\cdots$. 
Fig~\ref{SCVO-BCVO-E1-SM}  shows that with the experimental settings discussed in the main text, the values of the first mass for    compound   SrCo$_2$V$_2$O$_8$ and  BaCo$_2$V$_2$O$_8$  respectively  lies  well on the theoretical curves given by the scaling function (\ref{first-mass}), provided that the constants $C_{\rm lattice} \approx 4.7590$ and $3.8706$ near the critical fields are reasonably  close to the value $C_{\rm lattice} =4.40490857\cdots$  predicted from the quantum field theory \cite{Int.J.Mod.Phys.A4.4235.1989}.

\bibliography{sn-bibliography.bib}


\begin{thebibliography}{42}
\ifx \bisbn   \undefined \def \bisbn  #1{ISBN #1}\fi
\ifx \binits  \undefined \def \binits#1{#1}\fi
\ifx \bauthor  \undefined \def \bauthor#1{#1}\fi
\ifx \batitle  \undefined \def \batitle#1{#1}\fi
\ifx \bjtitle  \undefined \def \bjtitle#1{#1}\fi
\ifx \bvolume  \undefined \def \bvolume#1{\textbf{#1}}\fi
\ifx \byear  \undefined \def \byear#1{#1}\fi
\ifx \bissue  \undefined \def \bissue#1{#1}\fi
\ifx \bfpage  \undefined \def \bfpage#1{#1}\fi
\ifx \blpage  \undefined \def \blpage #1{#1}\fi
\ifx \burl  \undefined \def \burl#1{\textsf{#1}}\fi
\ifx \doiurl  \undefined \def \doiurl#1{\url{https://doi.org/#1}}\fi
\ifx \betal  \undefined \def \betal{\textit{et al.}}\fi
\ifx \binstitute  \undefined \def \binstitute#1{#1}\fi
\ifx \binstitutionaled  \undefined \def \binstitutionaled#1{#1}\fi
\ifx \bctitle  \undefined \def \bctitle#1{#1}\fi
\ifx \beditor  \undefined \def \beditor#1{#1}\fi
\ifx \bpublisher  \undefined \def \bpublisher#1{#1}\fi
\ifx \bbtitle  \undefined \def \bbtitle#1{#1}\fi
\ifx \bedition  \undefined \def \bedition#1{#1}\fi
\ifx \bseriesno  \undefined \def \bseriesno#1{#1}\fi
\ifx \blocation  \undefined \def \blocation#1{#1}\fi
\ifx \bsertitle  \undefined \def \bsertitle#1{#1}\fi
\ifx \bsnm \undefined \def \bsnm#1{#1}\fi
\ifx \bsuffix \undefined \def \bsuffix#1{#1}\fi
\ifx \bparticle \undefined \def \bparticle#1{#1}\fi
\ifx \barticle \undefined \def \barticle#1{#1}\fi
\bibcommenthead
\ifx \bconfdate \undefined \def \bconfdate #1{#1}\fi
\ifx \botherref \undefined \def \botherref #1{#1}\fi
\ifx \url \undefined \def \url#1{\textsf{#1}}\fi
\ifx \bchapter \undefined \def \bchapter#1{#1}\fi
\ifx \bbook \undefined \def \bbook#1{#1}\fi
\ifx \bcomment \undefined \def \bcomment#1{#1}\fi
\ifx \oauthor \undefined \def \oauthor#1{#1}\fi
\ifx \citeauthoryear \undefined \def \citeauthoryear#1{#1}\fi
\ifx \endbibitem  \undefined \def \endbibitem {}\fi
\ifx \bconflocation  \undefined \def \bconflocation#1{#1}\fi
\ifx \arxivurl  \undefined \def \arxivurl#1{\textsf{#1}}\fi
\csname PreBibitemsHook\endcsname

\bibitem[\protect\citeauthoryear{Stone et~al.}{2003}]{PhysRevLett.91.037205}
\begin{barticle}
\bauthor{\bsnm{Stone}, \binits{M.B.}},
\bauthor{\bsnm{Reich}, \binits{D.H.}},
\bauthor{\bsnm{Broholm}, \binits{C.}},
\bauthor{\bsnm{Lefmann}, \binits{K.}},
\bauthor{\bsnm{Rischel}, \binits{C.}},
\bauthor{\bsnm{Landee}, \binits{C.P.}},
\bauthor{\bsnm{Turnbull}, \binits{M.M.}}:
\batitle{Extended quantum critical phase in a magnetized spin-$\frac{1}{2}$
  antiferromagnetic chain}.
\bjtitle{Phys. Rev. Lett.}
\bvolume{91},
\bfpage{037205}
(\byear{2003})
\doiurl{10.1103/PhysRevLett.91.037205}
\end{barticle}
\endbibitem

\bibitem[\protect\citeauthoryear{Mourigal et~al.}{2013}]{Mourigal:2013}
\begin{barticle}
\bauthor{\bsnm{Mourigal}, \binits{M.}},
\bauthor{\bsnm{Enderle}, \binits{M.}},
\bauthor{\bsnm{Klöpperpieper}, \binits{A.}},
\bauthor{\bsnm{Caux}, \binits{J.-S.}},
\bauthor{\bsnm{Stunault}, \binits{A.}},
\bauthor{\bsnm{Rønnow}, \binits{H.M.}}:
\batitle{Fractional spinon excitations in the quantum heisenberg
  antiferromagnetic chain}.
\bjtitle{Nature Physics}
\bvolume{9}(\bissue{7}),
\bfpage{435}--\blpage{441}
(\byear{2013})
\doiurl{10.1038/nphys2652}
\end{barticle}
\endbibitem

\bibitem[\protect\citeauthoryear{He et~al.}{2017}]{PhysRevB.96.220401}
\begin{barticle}
\bauthor{\bsnm{He}, \binits{F.}},
\bauthor{\bsnm{Jiang}, \binits{Y.}},
\bauthor{\bsnm{Yu}, \binits{Y.-C.}},
\bauthor{\bsnm{Lin}, \binits{H.-Q.}},
\bauthor{\bsnm{Guan}, \binits{X.-W.}}:
\batitle{Quantum criticality of spinons}.
\bjtitle{Phys. Rev. B}
\bvolume{96},
\bfpage{220401}
(\byear{2017})
\doiurl{10.1103/PhysRevB.96.220401}
\end{barticle}
\endbibitem

\bibitem[\protect\citeauthoryear{Breunig et~al.}{2017}]{BREUNIG2017}
\begin{botherref}
\oauthor{\bsnm{Breunig}, \binits{O.}},
\oauthor{\bsnm{Garst}, \binits{M.}},
\oauthor{\bsnm{Klümper}, \binits{A.}},
\oauthor{\bsnm{Rohrkamp}, \binits{J.}},
\oauthor{\bsnm{Turnbull}, \binits{M.M.}},
\oauthor{\bsnm{Lorenz}, \binits{T.}}:
Quantum criticality in the spin-1/2 {Heisenberg} chain system copper pyrazine
  dinitrate.
Science Advances
\textbf{3}(12)
(2017)
\doiurl{10.1126/sciadv.aao3773}
\end{botherref}
\endbibitem

\bibitem[\protect\citeauthoryear{Channarayappa
  et~al.}{2024}]{Channarayappa2024}
\begin{botherref}
\oauthor{\bsnm{Channarayappa}, \binits{S.K.}},
\oauthor{\bsnm{Kumar}, \binits{S.}},
\oauthor{\bsnm{Vidhyadhiraja}, \binits{N.S.}},
\oauthor{\bsnm{Pujari}, \binits{S.}},
\oauthor{\bsnm{Saravanan}, \binits{M.P.}},
\oauthor{\bsnm{Sebastian}, \binits{A.}},
\oauthor{\bsnm{Choi}, \binits{E.S.}},
\oauthor{\bsnm{Chikara}, \binits{S.}},
\oauthor{\bsnm{Nambi}, \binits{D.}},
\oauthor{\bsnm{Suresh}, \binits{A.}},
\oauthor{\bsnm{Lal}, \binits{S.}},
\oauthor{\bsnm{Jaiswal-Nagar}, \binits{D.}}:
{Tomonaga–Luttinger} liquid and quantum criticality in spin-1/2
  antiferromagnetic {Heisenberg} chain {C}$_{14}${H}$_{18}${CuN}$_{4}$
  {O}$_{10}$ via {Wilson} ratio.
PNAS Nexus
\textbf{3}(9)
(2024)
\doiurl{10.1093/pnasnexus/pgae363}
\end{botherref}
\endbibitem

\bibitem[\protect\citeauthoryear{Giamarchi}{2004}]{Giamarchi:2004}
\begin{bbook}
\bauthor{\bsnm{Giamarchi}, \binits{T.}}:
\bbtitle{{Quantum Physics in One Dimension}}.
\bpublisher{Cambridge University Press},
\blocation{Cambridge}
(\byear{2004})
\end{bbook}
\endbibitem

\bibitem[\protect\citeauthoryear{Hauke et~al.}{2016}]{HaukeNatPhys2016}
\begin{barticle}
\bauthor{\bsnm{Hauke}, \binits{P.}},
\bauthor{\bsnm{Heyl}, \binits{M.}},
\bauthor{\bsnm{Tagliacozzo}, \binits{L.}},
\bauthor{\bsnm{Zoller}, \binits{P.}}:
\batitle{Measuring multipartite entanglement through dynamic susceptibilities}.
\bjtitle{Nature Physics}
\bvolume{12}(\bissue{8}),
\bfpage{778}--\blpage{782}
(\byear{2016})
\doiurl{10.1038/nphys3700}
\end{barticle}
\endbibitem

\bibitem[\protect\citeauthoryear{Sachdev}{2011}]{book_Sachdev2011}
\begin{bbook}
\bauthor{\bsnm{Sachdev}, \binits{S.}}:
\bbtitle{{Quantum} {Phase} {Transitions}},
\bedition{2}nd edn.
\bpublisher{Cambridge University Press},
\blocation{Cambridge}
(\byear{2011}).
\doiurl{10.1017/CBO9780511973765} .
\burl{https://www.cambridge.org/core/books/quantum-phase-transitions/33C1C81500346005E54C1DE4223E5562}
\end{bbook}
\endbibitem

\bibitem[\protect\citeauthoryear{Zamolodchikov}{1989}]{Int.J.Mod.Phys.A4.4235.1989}
\begin{barticle}
\bauthor{\bsnm{Zamolodchikov}, \binits{A.B.}}:
\batitle{{Integrals of {Massless} {Scattering} and {Perturbed} {Conformal}
  {Field} {Theory}}}.
\bjtitle{International Journal of Modern Physics A}
\bvolume{04}(\bissue{16}),
\bfpage{4235}--\blpage{4248}
(\byear{1989})
\doiurl{10.1142/S0217751X8900176X}
\end{barticle}
\endbibitem

\bibitem[\protect\citeauthoryear{Coldea et~al.}{2010}]{Science.327.177.2010}
\begin{barticle}
\bauthor{\bsnm{Coldea}, \binits{R.}},
\bauthor{\bsnm{Tennant}, \binits{D.A.}},
\bauthor{\bsnm{Wheeler}, \binits{E.M.}},
\bauthor{\bsnm{Wawrzynska}, \binits{E.}},
\bauthor{\bsnm{Prabhakaran}, \binits{D.}},
\bauthor{\bsnm{Telling}, \binits{M.}},
\bauthor{\bsnm{Habicht}, \binits{K.}},
\bauthor{\bsnm{Smeibidl}, \binits{P.}},
\bauthor{\bsnm{Kiefer}, \binits{K.}}:
\batitle{{Quantum Criticality in an Ising Chain: Experimental Evidence for
  Emergent ${E}_8$ Symmetry}}.
\bjtitle{Science}
\bvolume{327}(\bissue{5962}),
\bfpage{177}--\blpage{180}
(\byear{2010})
\doiurl{10.1126/science.1180085}
\end{barticle}
\endbibitem

\bibitem[\protect\citeauthoryear{Faure et~al.}{2018}]{Nat.Phys.14.716.2018}
\begin{barticle}
\bauthor{\bsnm{Faure}, \binits{Q.}},
\bauthor{\bsnm{Takayoshi}, \binits{S.}},
\bauthor{\bsnm{Petit}, \binits{S.}},
\bauthor{\bsnm{Simonet}, \binits{V.}},
\bauthor{\bsnm{Raymond}, \binits{S.}},
\bauthor{\bsnm{Regnault}, \binits{L.-P.}},
\bauthor{\bsnm{Boehm}, \binits{M.}},
\bauthor{\bsnm{White}, \binits{J.S.}},
\bauthor{\bsnm{Månsson}, \binits{M.}},
\bauthor{\bsnm{Rüegg}, \binits{C.}},
\bauthor{\bsnm{Lejay}, \binits{P.}},
\bauthor{\bsnm{Canals}, \binits{B.}},
\bauthor{\bsnm{Lorenz}, \binits{T.}},
\bauthor{\bsnm{Furuya}, \binits{S.C.}},
\bauthor{\bsnm{Giamarchi}, \binits{T.}},
\bauthor{\bsnm{Grenier}, \binits{B.}}:
\batitle{{Topological quantum phase transition in the Ising-like
  antiferromagnetic spin chain {BaCo$_2$V$_2$O$_8$}}}.
\bjtitle{Nature Physics}
\bvolume{14}(\bissue{7}),
\bfpage{716}--\blpage{722}
(\byear{2018})
\doiurl{10.1038/s41567-018-0126-8}
\end{barticle}
\endbibitem

\bibitem[\protect\citeauthoryear{Faure
  et~al.}{2019}]{Phys.Rev.Lett.123.027204.2019}
\begin{barticle}
\bauthor{\bsnm{Faure}, \binits{Q.}},
\bauthor{\bsnm{Takayoshi}, \binits{S.}},
\bauthor{\bsnm{Simonet}, \binits{V.}},
\bauthor{\bsnm{Grenier}, \binits{B.}},
\bauthor{\bsnm{M\aa{}nsson}, \binits{M.}},
\bauthor{\bsnm{White}, \binits{J.S.}},
\bauthor{\bsnm{Tucker}, \binits{G.S.}},
\bauthor{\bsnm{R\"uegg}, \binits{C.}},
\bauthor{\bsnm{Lejay}, \binits{P.}},
\bauthor{\bsnm{Giamarchi}, \binits{T.}},
\bauthor{\bsnm{Petit}, \binits{S.}}:
\batitle{{Tomonaga-Luttinger Liquid Spin Dynamics in the Quasi-One-Dimensional
  Ising-Like Antiferromagnet
  {${\mathrm{BaCo}}_{2}{\mathrm{V}}_{2}{\mathrm{O}}_{8}$}}}.
\bjtitle{Phys. Rev. Lett.}
\bvolume{123},
\bfpage{027204}
(\byear{2019})
\doiurl{10.1103/PhysRevLett.123.027204}
\end{barticle}
\endbibitem

\bibitem[\protect\citeauthoryear{Kimura
  et~al.}{2013}]{J.Phys.Soc.Jpn.82.033706.2013}
\begin{barticle}
\bauthor{\bsnm{Kimura}, \binits{S.}},
\bauthor{\bsnm{Okunishi}, \binits{K.}},
\bauthor{\bsnm{Hagiwara}, \binits{M.}},
\bauthor{\bsnm{Kindo}, \binits{K.}},
\bauthor{\bsnm{He}, \binits{Z.}},
\bauthor{\bsnm{Taniyama}, \binits{T.}},
\bauthor{\bsnm{Itoh}, \binits{M.}},
\bauthor{\bsnm{Koyama}, \binits{K.}},
\bauthor{\bsnm{Watanabe}, \binits{K.}}:
\batitle{{Collapse of Magnetic Order of the Quasi One-Dimensional Ising-Like
  Antiferromagnet {BaCo$_2$V$_2$O$_8$} in Transverse Fields}}.
\bjtitle{Journal of the Physical Society of Japan}
\bvolume{82}(\bissue{3}),
\bfpage{033706}
(\byear{2013})
\doiurl{10.7566/JPSJ.82.033706}
{\href{https://arxiv.org/abs/https://doi.org/10.7566/JPSJ.82.033706}{{https://doi.org/10.7566/JPSJ.82.033706}}}
\end{barticle}
\endbibitem

\bibitem[\protect\citeauthoryear{Cui
  et~al.}{2019}]{Phys.Rev.Lett.123.067203.2019}
\begin{barticle}
\bauthor{\bsnm{Cui}, \binits{Y.}},
\bauthor{\bsnm{Zou}, \binits{H.}},
\bauthor{\bsnm{Xi}, \binits{N.}},
\bauthor{\bsnm{He}, \binits{Z.}},
\bauthor{\bsnm{Yang}, \binits{Y.X.}},
\bauthor{\bsnm{Shu}, \binits{L.}},
\bauthor{\bsnm{Zhang}, \binits{G.H.}},
\bauthor{\bsnm{Hu}, \binits{Z.}},
\bauthor{\bsnm{Chen}, \binits{T.}},
\bauthor{\bsnm{Yu}, \binits{R.}},
\bauthor{\bsnm{Wu}, \binits{J.}},
\bauthor{\bsnm{Yu}, \binits{W.}}:
\batitle{{Quantum Criticality of the Ising-like Screw Chain Antiferromagnet
  ${\mathrm{SrCo}}_{2}{\mathrm{V}}_{2}{\mathrm{O}}_{8}$ in a Transverse
  Magnetic Field}}.
\bjtitle{Phys. Rev. Lett.}
\bvolume{123},
\bfpage{067203}
(\byear{2019})
\doiurl{10.1103/PhysRevLett.123.067203}
\end{barticle}
\endbibitem

\bibitem[\protect\citeauthoryear{Wang et~al.}{2018}]{Nature554.219.2018}
\begin{barticle}
\bauthor{\bsnm{Wang}, \binits{Z.}},
\bauthor{\bsnm{Wu}, \binits{J.}},
\bauthor{\bsnm{Yang}, \binits{W.}},
\bauthor{\bsnm{Bera}, \binits{A.K.}},
\bauthor{\bsnm{Kamenskyi}, \binits{D.}},
\bauthor{\bsnm{Islam}, \binits{A.T.M.N.}},
\bauthor{\bsnm{Xu}, \binits{S.}},
\bauthor{\bsnm{Law}, \binits{J.M.}},
\bauthor{\bsnm{Lake}, \binits{B.}},
\bauthor{\bsnm{Wu}, \binits{C.}},
\bauthor{\bsnm{Loidl}, \binits{A.}}:
\batitle{{Experimental observation of Bethe strings}}.
\bjtitle{Nature}
\bvolume{554}(\bissue{7691}),
\bfpage{219}--\blpage{223}
(\byear{2018})
\doiurl{10.1038/nature25466}
\end{barticle}
\endbibitem

\bibitem[\protect\citeauthoryear{Yang
  et~al.}{2018}]{Phys.Rev.Lett.121.103001.2018}
\begin{barticle}
\bauthor{\bsnm{Yang}, \binits{T.L.}},
\bauthor{\bsnm{Grisins}, \binits{P.}},
\bauthor{\bsnm{Chang}, \binits{Y.T.}},
\bauthor{\bsnm{Zhao}, \binits{Z.H.}},
\bauthor{\bsnm{Shih}, \binits{C.Y.}},
\bauthor{\bsnm{Giamarchi}, \binits{T.}},
\bauthor{\bsnm{Hulet}, \binits{R.G.}}:
\batitle{{Measurement of the Dynamical Structure Factor of a 1D Interacting
  Fermi Gas}}.
\bjtitle{Phys. Rev. Lett.}
\bvolume{121},
\bfpage{103001}
(\byear{2018})
\doiurl{10.1103/PhysRevLett.121.103001}
\end{barticle}
\endbibitem

\bibitem[\protect\citeauthoryear{Senaratne
  et~al.}{2022}]{Science.376.1305.2022}
\begin{barticle}
\bauthor{\bsnm{Senaratne}, \binits{R.}},
\bauthor{\bsnm{Cavazos-Cavazos}, \binits{D.}},
\bauthor{\bsnm{Wang}, \binits{S.}},
\bauthor{\bsnm{He}, \binits{F.}},
\bauthor{\bsnm{Chang}, \binits{Y.-T.}},
\bauthor{\bsnm{Kafle}, \binits{A.}},
\bauthor{\bsnm{Pu}, \binits{H.}},
\bauthor{\bsnm{Guan}, \binits{X.-W.}},
\bauthor{\bsnm{Hulet}, \binits{R.G.}}:
\batitle{{Spin-charge separation in a one-dimensional Fermi gas with tunable
  interactions}}.
\bjtitle{Science}
\bvolume{376}(\bissue{6599}),
\bfpage{1305}--\blpage{1308}
(\byear{2022})
\doiurl{10.1126/science.abn1719}
\end{barticle}
\endbibitem

\bibitem[\protect\citeauthoryear{Cheng
  et~al.}{2025}]{National.Science.Review.12.nwaf294.2025}
\begin{barticle}
\bauthor{\bsnm{Cheng}, \binits{S.}},
\bauthor{\bsnm{Chen}, \binits{Y.-Y.}},
\bauthor{\bsnm{Guan}, \binits{X.-W.}},
\bauthor{\bsnm{Yang}, \binits{W.-L.}},
\bauthor{\bsnm{Mondaini}, \binits{R.}},
\bauthor{\bsnm{Lin}, \binits{H.-Q.}}:
\batitle{{Exact spectral function of one-dimensional Bose gases}}.
\bjtitle{National Science Review}
\bvolume{12}(\bissue{9}),
\bfpage{294}
(\byear{2025})
\doiurl{10.1093/nsr/nwaf294}
{\href{https://arxiv.org/abs/https://academic.oup.com/nsr/article-pdf/12/9/nwaf294/63811209/nwaf294.pdf}{{https://academic.oup.com/nsr/article-pdf/12/9/nwaf294/63811209/nwaf294.pdf}}}
\end{barticle}
\endbibitem

\bibitem[\protect\citeauthoryear{Gao et~al.}{2025}]{PhysRevB111.L201117.2025}
\begin{barticle}
\bauthor{\bsnm{Gao}, \binits{Y.}},
\bauthor{\bsnm{Wang}, \binits{X.}},
\bauthor{\bsnm{Xi}, \binits{N.}},
\bauthor{\bsnm{Jiang}, \binits{Y.}},
\bauthor{\bsnm{Yu}, \binits{R.}},
\bauthor{\bsnm{Wu}, \binits{J.}}:
\batitle{{Spin dynamics and dark particle in a weak-coupled quantum Ising
  ladder with ${D}_{8}^{(1)}$ spectrum}}.
\bjtitle{Phys. Rev. B}
\bvolume{111},
\bfpage{201117}
(\byear{2025})
\doiurl{10.1103/PhysRevB.111.L201117}
\end{barticle}
\endbibitem

\bibitem[\protect\citeauthoryear{Mena
  et~al.}{2020}]{Phys.Rev.Lett.124.257201.2020}
\begin{barticle}
\bauthor{\bsnm{Mena}, \binits{M.}},
\bauthor{\bsnm{H\"anni}, \binits{N.}},
\bauthor{\bsnm{Ward}, \binits{S.}},
\bauthor{\bsnm{Hirtenlechner}, \binits{E.}},
\bauthor{\bsnm{Bewley}, \binits{R.}},
\bauthor{\bsnm{Hubig}, \binits{C.}},
\bauthor{\bsnm{Schollw\"ock}, \binits{U.}},
\bauthor{\bsnm{Normand}, \binits{B.}},
\bauthor{\bsnm{Kr\"amer}, \binits{K.W.}},
\bauthor{\bsnm{McMorrow}, \binits{D.F.}},
\bauthor{\bsnm{R\"uegg}, \binits{C.}}:
\batitle{{Thermal Control of Spin Excitations in the Coupled Ising-Chain
  Material ${\mathrm{RbCoCl}}_{3}$}}.
\bjtitle{Phys. Rev. Lett.}
\bvolume{124},
\bfpage{257201}
(\byear{2020})
\doiurl{10.1103/PhysRevLett.124.257201}
\end{barticle}
\endbibitem

\bibitem[\protect\citeauthoryear{Bera et~al.}{2020}]{Nat.Phys.16.625.2020}
\begin{barticle}
\bauthor{\bsnm{Bera}, \binits{A.K.}},
\bauthor{\bsnm{Wu}, \binits{J.}},
\bauthor{\bsnm{Yang}, \binits{W.}},
\bauthor{\bsnm{Bewley}, \binits{R.}},
\bauthor{\bsnm{Boehm}, \binits{M.}},
\bauthor{\bsnm{Xu}, \binits{J.}},
\bauthor{\bsnm{Bartkowiak}, \binits{M.}},
\bauthor{\bsnm{Prokhnenko}, \binits{O.}},
\bauthor{\bsnm{Klemke}, \binits{B.}},
\bauthor{\bsnm{Islam}, \binits{A.T.M.N.}},
\bauthor{\bsnm{Law}, \binits{J.M.}},
\bauthor{\bsnm{Wang}, \binits{Z.}},
\bauthor{\bsnm{Lake}, \binits{B.}}:
\batitle{{Dispersions of many-body Bethe strings}}.
\bjtitle{Nature Physics}
\bvolume{16}(\bissue{6}),
\bfpage{625}--\blpage{630}
(\byear{2020})
\doiurl{10.1038/s41567-020-0835-7}
\end{barticle}
\endbibitem

\bibitem[\protect\citeauthoryear{Lake et~al.}{2010}]{Nat.Phys.6.50.2010}
\begin{barticle}
\bauthor{\bsnm{Lake}, \binits{B.}},
\bauthor{\bsnm{Tsvelik}, \binits{A.M.}},
\bauthor{\bsnm{Notbohm}, \binits{S.}},
\bauthor{\bsnm{Tennant}, \binits{D.A.}},
\bauthor{\bsnm{Perring}, \binits{T.G.}},
\bauthor{\bsnm{Reehuis}, \binits{M.}},
\bauthor{\bsnm{Sekar}, \binits{C.}},
\bauthor{\bsnm{Krabbes}, \binits{G.}},
\bauthor{\bsnm{Büchner}, \binits{B.}}:
\batitle{{Confinement of fractional quantum number particles in a
  condensed-matter system}}.
\bjtitle{Nature Physics}
\bvolume{6}(\bissue{1}),
\bfpage{50}--\blpage{55}
(\byear{2010})
\doiurl{10.1038/nphys1462}
\end{barticle}
\endbibitem

\bibitem[\protect\citeauthoryear{Gannon et~al.}{2019}]{Nat.Commun.10.1123.2019}
\begin{barticle}
\bauthor{\bsnm{Gannon}, \binits{W.J.}},
\bauthor{\bsnm{Zaliznyak}, \binits{I.A.}},
\bauthor{\bsnm{Wu}, \binits{L.S.}},
\bauthor{\bsnm{Feiguin}, \binits{A.E.}},
\bauthor{\bsnm{Tsvelik}, \binits{A.M.}},
\bauthor{\bsnm{Demmel}, \binits{F.}},
\bauthor{\bsnm{Qiu}, \binits{Y.}},
\bauthor{\bsnm{Copley}, \binits{J.R.D.}},
\bauthor{\bsnm{Kim}, \binits{M.S.}},
\bauthor{\bsnm{Aronson}, \binits{M.C.}}:
\batitle{{Spinon confinement and a sharp longitudinal mode in {Yb$_2$Pt$_2$Pb}
  in magnetic fields}}.
\bjtitle{Nature Communications}
\bvolume{10}(\bissue{1}),
\bfpage{1123}
(\byear{2019})
\doiurl{10.1038/s41467-019-08715-y}
\end{barticle}
\endbibitem

\bibitem[\protect\citeauthoryear{Suzuki and
  Suga}{2018}]{Phys.Rev.B98.180406R2018}
\begin{barticle}
\bauthor{\bsnm{Suzuki}, \binits{T.}},
\bauthor{\bsnm{Suga}, \binits{S.-i.}}:
\batitle{{Quantized excitation spectra by magnon confinement in
  quasi-one-dimensional {$S=1$} spin systems}}.
\bjtitle{Phys. Rev. B}
\bvolume{98},
\bfpage{180406}
(\byear{2018})
\doiurl{10.1103/PhysRevB.98.180406}
\end{barticle}
\endbibitem

\bibitem[\protect\citeauthoryear{Bera et~al.}{2017}]{Phys.Rev.B96.054423.2017}
\begin{barticle}
\bauthor{\bsnm{Bera}, \binits{A.K.}},
\bauthor{\bsnm{Lake}, \binits{B.}},
\bauthor{\bsnm{Essler}, \binits{F.H.L.}},
\bauthor{\bsnm{Vanderstraeten}, \binits{L.}},
\bauthor{\bsnm{Hubig}, \binits{C.}},
\bauthor{\bsnm{Schollw\"ock}, \binits{U.}},
\bauthor{\bsnm{Islam}, \binits{A.T.M.N.}},
\bauthor{\bsnm{Schneidewind}, \binits{A.}},
\bauthor{\bsnm{Quintero-Castro}, \binits{D.L.}}:
\batitle{{Spinon confinement in a quasi-one-dimensional anisotropic Heisenberg
  magnet}}.
\bjtitle{Phys. Rev. B}
\bvolume{96},
\bfpage{054423}
(\byear{2017})
\doiurl{10.1103/PhysRevB.96.054423}
\end{barticle}
\endbibitem

\bibitem[\protect\citeauthoryear{He
  et~al.}{2020}]{Phys.Rev.Lett.125.190401.2020}
\begin{barticle}
\bauthor{\bsnm{He}, \binits{F.}},
\bauthor{\bsnm{Jiang}, \binits{Y.-Z.}},
\bauthor{\bsnm{Lin}, \binits{H.-Q.}},
\bauthor{\bsnm{Hulet}, \binits{R.G.}},
\bauthor{\bsnm{Pu}, \binits{H.}},
\bauthor{\bsnm{Guan}, \binits{X.-W.}}:
\batitle{{Emergence and Disruption of Spin-Charge Separation in One-Dimensional
  Repulsive Fermions}}.
\bjtitle{Phys. Rev. Lett.}
\bvolume{125},
\bfpage{190401}
(\byear{2020})
\doiurl{10.1103/PhysRevLett.125.190401}
\end{barticle}
\endbibitem

\bibitem[\protect\citeauthoryear{Mussardo}{2011}]{J.Stat.Mech.P01002.2011}
\begin{barticle}
\bauthor{\bsnm{Mussardo}, \binits{G.}}:
\batitle{Integrability, non-integrability and confinement}.
\bjtitle{Journal of Statistical Mechanics: Theory and Experiment}
\bvolume{2011}(\bissue{01}),
\bfpage{01002}
(\byear{2011})
\doiurl{10.1088/1742-5468/2011/01/P01002}
\end{barticle}
\endbibitem

\bibitem[\protect\citeauthoryear{Yang et~al.}{2023}]{Yang2023-JPA}
\begin{barticle}
\bauthor{\bsnm{Yang}, \binits{J.}},
\bauthor{\bsnm{Wang}, \binits{X.}},
\bauthor{\bsnm{Wu}, \binits{J.}}:
\batitle{Magnetic excitations in the one-dimensional {Heisenberg–Ising} model
  with external fields and their experimental realizations}.
\bjtitle{Journal of Physics A: Mathematical and Theoretical}
\bvolume{56}(\bissue{1}),
\bfpage{013001}
(\byear{2023})
\doiurl{10.1088/1751-8121/acad48}
\end{barticle}
\endbibitem

\bibitem[\protect\citeauthoryear{Lencsés et~al.}{2023}]{Lenceses-JPA}
\begin{barticle}
\bauthor{\bsnm{Lencsés}, \binits{M.}},
\bauthor{\bsnm{Mussardo}, \binits{G.}},
\bauthor{\bsnm{Takács}, \binits{G.}}:
\batitle{Quantum integrability vs experiments: correlation functions and
  dynamical structure factors}.
\bjtitle{Journal of Physics A: Mathematical and Theoretical}
\bvolume{56}(\bissue{38}),
\bfpage{383001}
(\byear{2023})
\doiurl{10.1088/1751-8121/acf255}
\end{barticle}
\endbibitem

\bibitem[\protect\citeauthoryear{Wang et~al.}{2015}]{Wang-PhysRevB.91.140404}
\begin{barticle}
\bauthor{\bsnm{Wang}, \binits{Z.}},
\bauthor{\bsnm{Schmidt}, \binits{M.}},
\bauthor{\bsnm{Bera}, \binits{A.K.}},
\bauthor{\bsnm{Islam}, \binits{A.T.M.N.}},
\bauthor{\bsnm{Lake}, \binits{B.}},
\bauthor{\bsnm{Loidl}, \binits{A.}},
\bauthor{\bsnm{Deisenhofer}, \binits{J.}}:
\batitle{Spinon confinement in the one-dimensional ising-like antiferromagnet
  {${\mathrm{SrCo}}_{2}{\mathrm{V}}_{2}{\mathrm{O}}_{8}$}}.
\bjtitle{Phys. Rev. B}
\bvolume{91},
\bfpage{140404}
(\byear{2015})
\doiurl{10.1103/PhysRevB.91.140404}
\end{barticle}
\endbibitem

\bibitem[\protect\citeauthoryear{Xi et~al.}{2025}]{f32m-kkzm}
\begin{barticle}
\bauthor{\bsnm{Xi}, \binits{N.}},
\bauthor{\bsnm{Wang}, \binits{X.}},
\bauthor{\bsnm{Gao}, \binits{Y.}},
\bauthor{\bsnm{Jiang}, \binits{Y.}},
\bauthor{\bsnm{Yu}, \binits{R.}},
\bauthor{\bsnm{Wu}, \binits{J.}}:
\batitle{Emergent {$D_{8}^{(1)}$} spectrum and topological soliton excitation
  in {${\mathrm{CoNb}}_{2}{\mathrm{O}}_{6}$}}.
\bjtitle{Phys. Rev. B}
\bvolume{112},
\bfpage{241104}
(\byear{2025})
\doiurl{10.1103/f32m-kkzm}
\end{barticle}
\endbibitem

\bibitem[\protect\citeauthoryear{Kj\"all
  et~al.}{2011}]{Phys.Rev.B83.020407.2011}
\begin{barticle}
\bauthor{\bsnm{Kj\"all}, \binits{J.A.}},
\bauthor{\bsnm{Pollmann}, \binits{F.}},
\bauthor{\bsnm{Moore}, \binits{J.E.}}:
\batitle{{Bound states and {${E}_{8}$} symmetry effects in perturbed quantum
  {Ising} chains}}.
\bjtitle{Phys. Rev. B}
\bvolume{83},
\bfpage{020407}
(\byear{2011})
\doiurl{10.1103/PhysRevB.83.020407}
\end{barticle}
\endbibitem

\bibitem[\protect\citeauthoryear{{Kumar
  Ghosh}}{2012}]{J.Magn.Magn.Mater.324.2907.2012}
\begin{barticle}
\bauthor{\bsnm{{Kumar Ghosh}}, \binits{A.}}:
\batitle{{Existence of staggered fields in the {Ising}-like antiferromagnetic
  compounds {CsCoCl}$_3$ and {CsCoBr}$_3$}}.
\bjtitle{Journal of Magnetism and Magnetic Materials}
\bvolume{324}(\bissue{18}),
\bfpage{2907}--\blpage{2913}
(\byear{2012})
\doiurl{10.1016/j.jmmm.2012.04.039}
\end{barticle}
\endbibitem

\bibitem[\protect\citeauthoryear{Grenier
  et~al.}{2015}]{Phys.Rev.Lett.114.017201.2015}
\begin{barticle}
\bauthor{\bsnm{Grenier}, \binits{B.}},
\bauthor{\bsnm{Petit}, \binits{S.}},
\bauthor{\bsnm{Simonet}, \binits{V.}},
\bauthor{\bsnm{Can\'evet}, \binits{E.}},
\bauthor{\bsnm{Regnault}, \binits{L.-P.}},
\bauthor{\bsnm{Raymond}, \binits{S.}},
\bauthor{\bsnm{Canals}, \binits{B.}},
\bauthor{\bsnm{Berthier}, \binits{C.}},
\bauthor{\bsnm{Lejay}, \binits{P.}}:
\batitle{{Longitudinal and Transverse Zeeman Ladders in the {Ising}-Like Chain
  Antiferromagnet {${\mathrm{BaCo}}_{2}{\mathrm{V}}_{2}{\mathrm{O}}_{8}$}}}.
\bjtitle{Phys. Rev. Lett.}
\bvolume{114},
\bfpage{017201}
(\byear{2015})
\doiurl{10.1103/PhysRevLett.114.017201}
\end{barticle}
\endbibitem

\bibitem[\protect\citeauthoryear{Amelin
  et~al.}{2020}]{Phys.Rev.B102.104431.2020}
\begin{barticle}
\bauthor{\bsnm{Amelin}, \binits{K.}},
\bauthor{\bsnm{Engelmayer}, \binits{J.}},
\bauthor{\bsnm{Viirok}, \binits{J.}},
\bauthor{\bsnm{Nagel}, \binits{U.}},
\bauthor{\bsnm{om}, \binits{T.}},
\bauthor{\bsnm{Lorenz}, \binits{T.}},
\bauthor{\bsnm{Wang}, \binits{Z.}}:
\batitle{{Experimental observation of quantum many-body excitations of
  {${E}_{8}$} symmetry in the {Ising} chain ferromagnet
  {${\mathrm{CoNb}}_{2}{\mathrm{O}}_{6}$}}}.
\bjtitle{Phys. Rev. B}
\bvolume{102},
\bfpage{104431}
(\byear{2020})
\doiurl{10.1103/PhysRevB.102.104431}
\end{barticle}
\endbibitem

\bibitem[\protect\citeauthoryear{Zhang
  et~al.}{2020}]{Phys.Rev.B101.220411R2020}
\begin{barticle}
\bauthor{\bsnm{Zhang}, \binits{Z.}},
\bauthor{\bsnm{Amelin}, \binits{K.}},
\bauthor{\bsnm{Wang}, \binits{X.}},
\bauthor{\bsnm{Zou}, \binits{H.}},
\bauthor{\bsnm{Yang}, \binits{J.}},
\bauthor{\bsnm{Nagel}, \binits{U.}},
\bauthor{\bsnm{om}, \binits{T.}},
\bauthor{\bsnm{Dey}, \binits{T.}},
\bauthor{\bsnm{Nugroho}, \binits{A.A.}},
\bauthor{\bsnm{Lorenz}, \binits{T.}},
\bauthor{\bsnm{Wu}, \binits{J.}},
\bauthor{\bsnm{Wang}, \binits{Z.}}:
\batitle{{Observation of {${E}_{8}$} particles in an {Ising} chain
  antiferromagnet}}.
\bjtitle{Phys. Rev. B}
\bvolume{101},
\bfpage{220411}
(\byear{2020})
\doiurl{10.1103/PhysRevB.101.220411}
\end{barticle}
\endbibitem

\bibitem[\protect\citeauthoryear{Zou
  et~al.}{2021}]{Phys.Rev.Lett.127.077201.2021}
\begin{barticle}
\bauthor{\bsnm{Zou}, \binits{H.}},
\bauthor{\bsnm{Cui}, \binits{Y.}},
\bauthor{\bsnm{Wang}, \binits{X.}},
\bauthor{\bsnm{Zhang}, \binits{Z.}},
\bauthor{\bsnm{Yang}, \binits{J.}},
\bauthor{\bsnm{Xu}, \binits{G.}},
\bauthor{\bsnm{Okutani}, \binits{A.}},
\bauthor{\bsnm{Hagiwara}, \binits{M.}},
\bauthor{\bsnm{Matsuda}, \binits{M.}},
\bauthor{\bsnm{Wang}, \binits{G.}},
\bauthor{\bsnm{Mussardo}, \binits{G.}},
\bauthor{\bsnm{H\'ods\'agi}, \binits{K.}},
\bauthor{\bsnm{Kormos}, \binits{M.}},
\bauthor{\bsnm{He}, \binits{Z.}},
\bauthor{\bsnm{Kimura}, \binits{S.}},
\bauthor{\bsnm{Yu}, \binits{R.}},
\bauthor{\bsnm{Yu}, \binits{W.}},
\bauthor{\bsnm{Ma}, \binits{J.}},
\bauthor{\bsnm{Wu}, \binits{J.}}:
\batitle{{{${E}_{8}$} Spectra of {Quasi-One-Dimensional} {Antiferromagnet}
  {${\mathrm{BaCo}}_{2}{\mathrm{V}}_{2}{\mathrm{O}}_{8}$} under Transverse
  Field}}.
\bjtitle{Phys. Rev. Lett.}
\bvolume{127},
\bfpage{077201}
(\byear{2021})
\doiurl{10.1103/PhysRevLett.127.077201}
\end{barticle}
\endbibitem

\bibitem[\protect\citeauthoryear{Wang et~al.}{2024}]{Sci.Bull.69.2974.2024}
\begin{barticle}
\bauthor{\bsnm{Wang}, \binits{X.}},
\bauthor{\bsnm{Puzniak}, \binits{K.}},
\bauthor{\bsnm{Schmalzl}, \binits{K.}},
\bauthor{\bsnm{Balz}, \binits{C.}},
\bauthor{\bsnm{Matsuda}, \binits{M.}},
\bauthor{\bsnm{Okutani}, \binits{A.}},
\bauthor{\bsnm{Hagiwara}, \binits{M.}},
\bauthor{\bsnm{Ma}, \binits{J.}},
\bauthor{\bsnm{Wu}, \binits{J.}},
\bauthor{\bsnm{Lake}, \binits{B.}}:
\batitle{{Spin dynamics of the {$E_8$} particles}}.
\bjtitle{Science Bulletin}
\bvolume{69}(\bissue{19}),
\bfpage{2974}--\blpage{2977}
(\byear{2024})
\doiurl{10.1016/j.scib.2024.07.040}
\end{barticle}
\endbibitem

\bibitem[\protect\citeauthoryear{Zhang
  et~al.}{2021}]{Phys.Rev.B103.144405.2021}
\begin{barticle}
\bauthor{\bsnm{Zhang}, \binits{X.}},
\bauthor{\bsnm{He}, \binits{Z.}},
\bauthor{\bsnm{Hao}, \binits{Y.}},
\bauthor{\bsnm{Shen}, \binits{Y.}},
\bauthor{\bsnm{Shen}, \binits{S.}},
\bauthor{\bsnm{Feng}, \binits{Y.}},
\bauthor{\bsnm{Xu}, \binits{G.}},
\bauthor{\bsnm{Butch}, \binits{N.P.}},
\bauthor{\bsnm{Nilsen}, \binits{G.J.}},
\bauthor{\bsnm{Wang}, \binits{W.}},
\bauthor{\bsnm{Zhao}, \binits{J.}}:
\batitle{{Quantum phase transitions in a quasi-one-dimensional {Ising} quantum
  magnet in transverse fields}}.
\bjtitle{Phys. Rev. B}
\bvolume{103},
\bfpage{144405}
(\byear{2021})
\doiurl{10.1103/PhysRevB.103.144405}
\end{barticle}
\endbibitem

\bibitem[\protect\citeauthoryear{}{}]{SM}
\begin{botherref}
The Supplemental Material provides detailed calculation of the dynamical
  structure factors for the quasi-1D antiferromagnets Sr/BaCo${}_2$V2O${}_8$.
  Description on experimental and theoretical results are also included.
\end{botherref}
\endbibitem

\bibitem[\protect\citeauthoryear{Carr and
  Tsvelik}{2003}]{PhysRevLett.90.177206}
\begin{barticle}
\bauthor{\bsnm{Carr}, \binits{S.T.}},
\bauthor{\bsnm{Tsvelik}, \binits{A.M.}}:
\batitle{Spectrum and correlation functions of a quasi-one-dimensional quantum
  ising model}.
\bjtitle{Phys. Rev. Lett.}
\bvolume{90},
\bfpage{177206}
(\byear{2003})
\doiurl{10.1103/PhysRevLett.90.177206}
\end{barticle}
\endbibitem

\bibitem[\protect\citeauthoryear{Ishimura and
  Shiba}{1980}]{Prog.Theor.Phys.63.743.1980}
\begin{barticle}
\bauthor{\bsnm{Ishimura}, \binits{N.}},
\bauthor{\bsnm{Shiba}, \binits{H.}}:
\batitle{{Dynamical {Correlation Functions of One-Dimensional Anisotropic
  Heisenberg Model with Spin 1/2. I: Ising-Like Antiferromagnets}}}.
\bjtitle{Progress of Theoretical Physics}
\bvolume{63}(\bissue{3}),
\bfpage{743}--\blpage{758}
(\byear{1980})
\doiurl{10.1143/PTP.63.743}
\end{barticle}
\endbibitem

\end{thebibliography}

\end{document}